\documentclass[11pt,a4paper]{article}
\usepackage[margin=1in]{geometry}
\usepackage{amsmath,amssymb,amsthm,mathtools}
\usepackage{booktabs}
\usepackage{tikz-cd}
\usepackage[colorlinks=true,linkcolor=blue,citecolor=blue]{hyperref}
\hypersetup{pdftitle={Ordering, Polarization and Priors: Star Products on the Flat Kahler Cell},pdfauthor={Carlos Alberto Alcalde}}
\renewcommand{\S}{\mbox{$\mathsection$}}

\newtheorem{theorem}{Theorem}[section]
\newtheorem{proposition}[theorem]{Proposition}
\newtheorem{lemma}[theorem]{Lemma}
\newtheorem{corollary}[theorem]{Corollary}
\theoremstyle{definition}
\newtheorem{definition}[theorem]{Definition}
\newtheorem{example}[theorem]{Example}
\theoremstyle{remark}
\newtheorem{remark}[theorem]{Remark}

\newcommand{\g}{\mathfrak{g}}
\newcommand{\h}{\mathfrak{h}}
\newcommand{\kk}{\mathfrak{k}}
\newcommand{\pp}{\mathfrak{p}}
\newcommand{\Ad}{\operatorname{Ad}}
\newcommand{\ad}{\operatorname{ad}}

\newcommand{\Stab}{\operatorname{Stab}}
\newcommand{\Tr}{\operatorname{Tr}}
\newcommand{\tr}{\operatorname{tr}}
\newcommand{\diag}{\operatorname{diag}}
\newcommand{\Exp}{\operatorname{Exp}}
\newcommand{\Op}{\operatorname{Op}}
\newcommand{\Sym}{\operatorname{Sym}}
\newcommand{\End}{\operatorname{End}}

\newcommand{\Var}{\operatorname{Var}}
\newcommand{\re}{\operatorname{Re}}

\newcommand{\Oo}{\mathcal{O}}
\newcommand{\EE}{\mathcal{E}}
\newcommand{\PP}{\mathbb{E}}
\newcommand{\R}{\mathbb{R}}

\newcommand{\C}{\mathbb{C}}
\newcommand{\N}{\mathbb{N}}
\newcommand{\CP}{\mathbb{CP}}
\newcommand{\pair}[2]{\langle #1,#2\rangle}
\newcommand{\st}{\star}
\newcommand{\wb}{\bar w}
\newcommand{\zb}{\bar z}
\newcommand{\T}{\mathsf{T}}
\newcommand{\HV}{H(V)}
\newcommand{\Fock}{\mathcal{F}_{J,\lambda}}
\newcommand{\cen}{\mathbf{1}}

\begin{document}

\begin{center}
\vspace*{2em}
{\Large Ordering, Polarization and Priors:}\\[6pt]
{\large Star Products on the Flat K\"ahler Cell}\\[20pt]
{\large Carlos Alberto Alcalde}\\[8pt]
{\small NXP Semiconductors, Grenoble, France\quad\texttt{alcaldecarlos09@gmail.com}}\\[2pt]
{\small ORCID 0000-0002-4667-8154}
\end{center}
\vspace{1.5em}

\begin{abstract} Representation theory enters physics by representing symmetries as linear transformations. Yet operator ordering, the selection of irreducible sectors, and probabilistic interpretation are usually treated separately. We show that on a flat K\"ahler covariance cell they arise from one structure. Fronsdal's invariant equations determine the star exponential up to an ordering function on translations and a character on compact rotations. The weight labels the coadjoint orbit and fixes its Casimir data, hence its symplectic size. For the Heisenberg orbit its central component is $1/\lambda$, the inverse covariance-cell scale. On compact rotations, character freedom shifts the chosen normalization of the moment map and is read as the zero-point energy. The ordering function is the characteristic function of a statistical prior, while the star polarization selecting the irreducible sector uniquely fixes the Gaussian prior of the cell. Symmetrization corresponds to the point mass prior and is the only ordering covariant under the full symplectic group. More generally, Gaussian orderings are parametrized by quadratic Hamiltonians $H_B$, or equivalently by elements $B\in\mathfrak{sp}(V,\omega)^{\mathbb C}$. 
Transport positivity places a lower bound on the covariance in every symplectic plane. Attaining this bound in every plane is precisely the balanced-cell condition.
The construction combines Kirillov's orbit method, spherical functions, Fronsdal's adapted Fourier transform, and K\"ahler geometry. The star exponential follows directly from the K\"ahler potential; its Fourier development determines the available spectral alternatives, their multiplicities, and the simplex of probability laws. Its ordering function, zero-point character, and squeeze amplitude are restrictions of one vacuum matrix element of the metaplectic representation. \end{abstract}

\noindent\textbf{Keywords:} star products; star exponential; Fronsdal's adapted
Fourier transform; spherical functions; Gelfand pairs; coadjoint orbits;
Kirillov's orbit method; Calabi diastasis; K\"ahler geometry; ordering and
statistical priors; Gaussian orderings; Cartan decomposition; Bochner--Godement theorem.\\
\textbf{MSC 2020:} 53D55, 22E30, 43A90, 81S10, 62F15.

\begin{flushright}
\emph{To the memory of Chris and Moshe}
\end{flushright}

\tableofcontents

\section{Introduction}

Quantum theory has operator
ordering ambiguities; in phase-space formulations it requires the isolation
of a sector, a polarization, in order to obtain an irreducible
representation; and it has a statistical interpretation which belongs to
the theory from the start. These are usually treated as three separate
matters, of quantization, of representation theory and of interpretation.
The point of this paper is that in the flat K\"ahler model they are one
structure: \emph{the ordering is a prior, the polarization selects the
prior, and the irreducible sector is the space of one state.}

The model is a \emph{covariance cell} \cite{CC}: a linear symplectic space
$(V,\omega)$ of dimension $2N$ with a compatible complex structure $J$ and a
scale $\lambda>0$. Two groups act on it, the translations (the Heisenberg group
$\HV$) and the unitary rotations (a compact group $K\subset U(V,\omega,J)$);
together they form the affine unitary group $G_J=(K\ltimes V)\times\R$ of the
cell. The tool is Fronsdal's star exponential \cite{Fr}, which he
characterizes by invariant differential equations and the group law, and
which these do not determine: what is left is the ordering. By \emph{prior}
we mean a probability distribution expressing what is assumed before any
observation.

Although the paper begins from questions usually associated with quantum theory, the structures studied below are not, by themselves, specifically quantum. Symplectic geometry, compatible complex structures, probability amplitudes, polarizations, reproducing kernels, priors and group representations all have meanings independently of quantum mechanics. To begin a quantum interpretation one must add a further datum: a noncommutative algebra of observables, obtained here by replacing the pointwise product of functions by a star product. The present paper studies the geometry, harmonic analysis and statistical meaning of this deformation, but it does not propose a theory of quantum measurement and introduces no state-update rule. Thus ``quantum'' refers here only to the possible interpretation of the star algebra; the results themselves concern star products, positive functionals and their representations, and should be read without assuming quantum mechanics.
\bigskip

\emph{The main result.} On a cell, Fronsdal's equations for the star
exponential $E$ of $G_J$ read
\[
r(X)E=\Big(\bar Z_X+\frac i\lambda h_X\Big)E,\qquad
l(X)E=\Big(Z_X-\frac i\lambda h_X\Big)E ,
\]
where $r(X)$, $l(X)$ are the invariant derivatives on the group, $h_X$ is the
classical Hamiltonian of $X$, and $Z_X$, $\bar Z_X$ are the holomorphic and
antiholomorphic halves of its Hamiltonian vector field: the weight is the
moment map, split by the complex structure (Theorem~\ref{thm:fronsdal}).
\begin{center}
\fbox{\parbox{0.92\textwidth}{
\begin{enumerate}
\item[(1)] \emph{What the weight leaves free is the ordering.} For the
translations, the central character and equivariance determine the star
exponential only up to an ordering function,
$E_x(u,t)=D(u)\,e^{\frac i\lambda(\omega(u,x)+t)}$ with $D(0)=1$
(Theorem~\ref{thm:lift}), and each $D$ is the star exponential of an
invariant ordering $\st_D$ (Proposition~\ref{prop:starD}). For the rotations
the freedom is a constant in the moment map, a character of $K$.
\item[(2)] \emph{The ordering is a prior.} $D$ is the characteristic function of
a normalized functional $\nu_D$ on phase space, and the star exponential of
$\st_D$ is the symmetric (Moyal) one averaged over the noise $\nu_D$
(Proposition~\ref{prop:noise}). For the rotations the character is
$\det^{-k/2}$, the exponential of the zero-point energy, $k=0,1,2$ for the normal, symmetric
and antinormal orderings (Proposition~\ref{prop:order}).
\item[(3)] \emph{The polarization selects the prior.} One polarizes to obtain
an irreducible representation; on the cell the $\st$-polarization produces
the Fock module and its vacuum (Proposition~\ref{prop:gns}). The polarized
halves of the equations admit one solution only,
$D=D_J=e^{-g_J(u,u)/4\lambda}$ (Corollary~\ref{cor:polar}): choosing a cell is
choosing the centred Gaussian prior of covariance $\tfrac\lambda2\Sigma_J$, the
extremal prior that is both noise-positive and transport-positive
(Proposition~\ref{prop:heis}). \emph{The Gaussian prior is the price of
irreducibility.} Covariance under all of $Sp(V,\omega)$, which preserves no
polarization, forces instead the Moyal ordering and the sharp prior
$\delta_0$, which is noise-positive but not transport-positive.
\item[(4)] \emph{The three are one parameter.} The Gaussian orderings of Omori,
Maeda, Miyazaki and Yoshioka \cite{OMMY05,OMMY14,Yos17} are parametrized by
the quadratic Hamiltonians $H_B$, i.e.\ by $B\in\mathfrak{sp}(V,\omega)^{\C}$, with
ordering function $D_B=e^{-H_B/2\lambda}$; Yoshioka's parameter and Fronsdal's ordering function are Fourier transforms of each other (\S\ref{sec:gaussfam}). In the Cartan
decomposition $\mathfrak{sp}(V,\omega)=\kk_J\oplus\pp_J$ of \cite{CC}
\[
\begin{array}{lll}
\text{zero-point energy} &\longleftrightarrow& \text{the component of $B$ in $\kk_J$},\\
\text{$\st$-polarization} &\longleftrightarrow& B^{2}=-1,\\
\text{probability prior} &\longleftrightarrow& H_B\ge0 .
\end{array}
\]
The orderings that are polarized and whose prior is a probability are
exactly the cells, the adjoint orbit $Sp(V,\omega)\cdot J$, i.e.\ the Siegel
space, which is the statistical manifold of the pure Gaussian priors
(Theorem~\ref{thm:three}).
\end{enumerate}}}
\end{center}
Items (1)--(3) are proved in \S\S\ref{sec:fronsdal} and~\ref{sec:prior}, and
item (4) in Section~\ref{sec:yoshioka}.

Three pairwise relationships have been studied before:

 (a) \emph{Ordering and
smoothing.} That the rules of association between operators and functions
are classified by filter functions, our ordering functions, is due to
Agarwal and Wolf \cite{AW68,AW70} (in time--frequency analysis they are the
Cohen kernels \cite{Coh66}), and the normal, symmetric and antinormal
orderings are related by Gaussian convolution in the $s$-parametrized family
of Cahill and Glauber \cite{CG}. The Gaussian orderings with an arbitrary
complex symmetric parameter, their intertwiners and their star exponentials
were studied by Omori, Maeda, Miyazaki and Yoshioka \cite{OMMY05,OMMY14}.

(b) \emph{Ordering and noise.} In quantum optics the ordering parameter of a
measured quasi-probability is fixed by the efficiency of the detector
\cite{BW96,WV96}: a lossy instrument measures a smoother ordering. Werner's
quantum harmonic analysis \cite{Wer84} and Prugove\v{c}ki's stochastic phase
space \cite{Pru} give the operator form: covariant phase-space observables
are convolutions with a fiducial state. On the side of states, de Gosson's
\emph{quantum blobs} \cite{dG04,dG13}, the images of a ball of minimal
uncertainty under the linear symplectic maps, are the same family
$Sp(V,\omega)\cdot J$ as the cells of \cite{CC}, obtained from the uncertainty
principle and identified with the squeezed coherent states, i.e.\ with the
metaplectic orbit of the vacuum. 

(c) \emph{Polarization and
smoothing.} In geometric quantization, K\"ahler polarizations are reached
from real ones by Hamiltonian flows in imaginary time, and the corresponding
unitary maps are heat operators, i.e.\ Gaussian convolutions: the coherent
state transform of Hall \cite{Hal94} and its interpretation by Kirwin,
Mour\~ao and Nunes \cite{KMNjfa,KMNjmp}. For compact groups, $s$-parametrized
phase-space functions were constructed by Brif and Mann \cite{BM99}.

What is new here, to the best of our knowledge, is the closing of the triangle and its
statistical reading. Fronsdal's $\st$-polarization, imposed for
irreducibility, is what \emph{selects} the ordering function; the ordering function is
then a \emph{prior} in the Bayesian sense, to which invariance (Jaynes) and
maximum entropy apply; and the prior is carried by geometric data: the cell
for the translations, a character of the vacuum for the compact rotations,
and, for the whole Gaussian family, an element of the symplectic Lie algebra
read through its Cartan decomposition. In the optical literature the
Gaussian is a defect of the detector; here it is a choice, forced by
irreducibility, with a definite statistical meaning. The idea that an
ordering is a prior was proposed in \cite{AT2}, and for Gaussian priors on
the translations it was proved in \cite{CC}. Besides the main result, the
following statements have, as far as we know, no counterpart in the
literature on orderings:
\begin{itemize}
\item the transport-positive Gaussian priors are the elements whose Williamson
spectrum is at least one, the spectrum being a set of temperatures, and
the positivity of Fronsdal's ordering function is a Bochner--Godement statement on
the levels
(Theorems~\ref{thm:three} and~\ref{thm:thermal});
\item in the cell ordering the star exponential of a quadratic Hamiltonian
has no prefactor on the rotations $\kk_J$ and the squeezed-vacuum amplitude
on the squeezes $\pp_J$; the zero-point energy, the ordering function of a cell and the amplitude of a squeeze are restrictions of one
vacuum matrix element of the metaplectic representation, as proposed in
\cite{AT2} (Theorem~\ref{thm:metaplectic});
\item (in Appendix~\ref{sec:rkhs}) a reproducing kernel space on the group is, under Fronsdal's
transform, the ideal of a star idempotent; the $\st$-polarization is the
lowest band of sampling theory, the reproducing kernel is the star
exponential, and the higher bands are vector coherent states
(Theorem~\ref{thm:rkhs}, Proposition~\ref{prop:vcs});
\item on the central circle the maximum-entropy prior at fixed energy is
Planck's law, and imaginary time along the circle is inverse temperature
(Theorem~\ref{thm:thermal}).
\end{itemize}

These statements need the whole
construction to be explicit. Two standard routes lead from a group to a phase space: Kirillov's reduction of $T^*G$ and the spherical route, in which the spherical functions of $(G\times G,\diag G)$ are lifted to the orbit by Fronsdal's star exponential. On a cell there is a third ingredient, the K\"ahler
geometry. In the flat case the first route is exactly the classical limit of
the second, with no correction factors, and the star exponential can be
written down from the K\"ahler potential alone (Theorem~\ref{thm:potential}),
so that the representation is an output and not an input. Accordingly all
results are formulated in the cell algebra, with the cells $\rho_x$, the trace
and one-sided ideals; the Hilbert space is the Fock module of \cite{CC}, and
operator notation (coherent states, density matrices) is defined from the
cell and used for comparison only (\S\ref{sec:fockmod}). The two routes are described at the start of
\S\ref{sec:tour}.

The paper is organized as follows. Sections~\ref{sec:kirillov}--\ref{sec:plancherel} construct the star exponential on the cell and identify its sectors; Sections~\ref{sec:primer}--\ref{sec:prior} make its statistical content explicit and prove items~(1)--(3); Section~\ref{sec:yoshioka} proves item~(4) and the metaplectic theorem. Section~\ref{sec:tour} is a guided tour of the general
picture, with the Heisenberg group as worked example; any reader may start
there. A reader coming from deformation quantization will find the star
exponential computed from the K\"ahler potential in \S\ref{sec:kahler} and
Fronsdal's equations, the $\st$-polarization and the GNS construction in
\S\ref{sec:fronsdal}. A reader coming from statistics may go from
\S\ref{sec:conv} directly to Sections~\ref{sec:primer}--\ref{sec:prior}, returning to Sections~\ref{sec:kirillov}--\ref{sec:plancherel} for the formulas it
quotes. Example~\ref{ex:N1} below contains, for one degree of freedom, every
phenomenon of the paper, and a list of symbols follows \S\ref{sec:conv}.

\emph{Harmonic analysis.} The construction has a counterpart in sampling
theory on commutative spaces \cite{CO}: Fronsdal's transform maps the
reproducing kernel spaces on the group, among them the spaces of bandlimited
functions, to ideals of star idempotents, and the $\st$-polarization is the
lowest band. The main result does not depend on this, and it is developed
separately in Appendix~\ref{sec:rkhs}, which can be read after Section~\ref{sec:plancherel}; only
the Plancherel formula for Fronsdal's transform and the description of the
irreducible sector are kept in the main text (\S\ref{sec:plancherel}).

\begin{example}[The example to keep in mind]\label{ex:N1}
Let $N=1$: $V=\R^{2}$, $\omega=dq\wedge dp$, $z=(q+ip)/\sqrt2$. The cell is a
disc of area of order $\lambda$. The translations are generated by the linear
functions, the rotations by the oscillator $H_0=\zb z=\tfrac12(q^{2}+p^{2})$.
Their star exponentials in the cell product are
\[
E(u)=e^{-|u|^{2}/2\lambda}\,e^{(\bar uz-\zb u)/\lambda},\qquad
E(e^{-i\theta})=\exp\Big[\frac{\zb z}{\lambda}\,(e^{i\theta}-1)\Big]
=\sum_{m\ge0}e^{im\theta}\,e^{-\zb z/\lambda}\frac{(\zb z/\lambda)^{m}}{m!}.
\]
The first is a Gaussian times a phase: its modulus is $e^{-D/2\lambda}$ with
$D=|u|^{2}$ the squared distance between $z$ and $z+u$. The second is the
generating function of a Poisson law; its frequencies $m\in\N$ are the
weights, and its trace is $\sum_me^{im\theta}=1/(1-e^{i\theta})$, the character
of the oscillator representation \cite[eq.~(69)]{AT1}. Everything below is a
development of these two formulas.
\end{example}

\section{Covariance cells: setting and conventions}\label{sec:conv} This section recalls the  construction of~\cite{CC} in the form needed below. Starting from classical square-root probability amplitudes and their Koopman transport,~\cite{CC} associates with a balanced Gaussian covariance a positive polarization, a separated star product, and a polarized module. We suppress the preceding nonlinear construction and retain these flat-fibre objects. We use \[ \iota_{X_H}\omega=dH,\qquad \{F,G\}=\omega(X_F,X_G),\qquad X_G(F)=\{F,G\}, \] and, for $A\in\mathfrak{sp}(V,\omega)$, \[ H_A(x)=\frac12\omega(Ax,x), \qquad \{H_A,H_B\}=H_{[A,B]}. \] No Planck constant is introduced: $\lambda>0$ is the symplectic resolution scale of the covariance cell.
\subsection{Balanced covariance cells} Let $(V,\omega)$ be a real symplectic vector space of dimension $2N$. A positive covariance $\Sigma$ is \emph{balanced at scale $\lambda$} when all its Williamson symplectic eigenvalues equal $\lambda$. By~\cite[Proposition~4.1]{CC}, this holds if and only if \begin{equation}\label{eq:balanced} \Sigma=\lambda\Sigma_J, \qquad \Sigma_J=g_J^{-1}, \qquad g_J(u,v)=\omega(u,Jv), \end{equation} for a unique complex structure $J$ compatible with $\omega$. Equivalently, $J$ determines the positive complex Lagrangian \begin{equation}\label{eq:positiveL} L_J=\{x-iJx:x\in V\}\subset V^{\mathbb C}. \end{equation} Indeed, for the Hermitian form \[ H(\xi,\eta)=-i\omega(\xi,\bar\eta), \] one has \[ H(x-iJx,x-iJx)=2g_J(x,x)>0. \] Conversely, a positive Lagrangian $L$ with $V^{\mathbb C}=L\oplus\bar L$ determines $J$ by $J|_L=i$ and $J|_{\bar L}=-i$. Thus \begin{equation}\label{eq:celldictionary} \text{balanced covariance cell} \longleftrightarrow \text{compatible complex structure} \longleftrightarrow \text{positive Lagrangian}. \end{equation} At fixed $\lambda$, the space of cells is the Siegel space \begin{equation}\label{eq:siegelspace} \mathcal J_+(V,\omega) \simeq Sp(V,\omega)/U(V,\omega,J). \end{equation} Its Cartan decomposition is \begin{equation}\label{eq:cartanreview} \mathfrak{sp}(V,\omega) = \mathfrak k_J\oplus\mathfrak p_J, \qquad \mathfrak k_J=\{A:[A,J]=0\}, \qquad \mathfrak p_J=\{A:AJ+JA=0\}. \end{equation} The directions $\mathfrak k_J$ preserve the cell, whereas $\mathfrak p_J$ squeezes it. A symplectic map $S$ transports the cell according to \begin{equation}\label{eq:celltransportreview} J\mapsto SJS^{-1}, \qquad \Sigma_J\mapsto S\Sigma_JS^T, \qquad L_J\mapsto SL_J. \end{equation} 

\subsection{The cell product and Gaussian resolution} \label{sec:cellproductreview} Write $V_J$ for $V$ regarded as a complex vector space through $J$, and choose coordinates $z=(z^1,\ldots,z^N)$ unitary for $g_J$. On the K\"ahler double, $(\bar w,z)$ are independent coordinates and \begin{equation}\label{eq:potentialreview} \Phi_J(\bar w,z)=\bar w^Tz. \end{equation} The separated cell product is \begin{equation}\label{eq:star} F\star G = \sum_{r\geq0}\frac{\lambda^r}{r!} \bigl( \partial_{\bar a_1}\cdots\partial_{\bar a_r}F \bigr) \bigl( \partial_{a_1}\cdots\partial_{a_r}G \bigr), \end{equation} so that \begin{equation}\label{eq:basiccommutator} [\bar w^{\bar a},z^b]_\star=\lambda\delta^{ab}, \qquad a(z)\star F=a(z)F, \qquad F\star b(\bar w)=Fb(\bar w). \end{equation} The involution is \begin{equation}\label{eq:involution} F^*(\bar w,z)=\overline{F(\bar z,\bar{\bar w})}. \end{equation} Calabi's diastasis is \begin{equation}\label{eq:diast} \mathcal D_J(x,y) = \Phi_J(\bar x,x)+\Phi_J(\bar y,y) -\Phi_J(\bar x,y)-\Phi_J(\bar y,x) = \frac12g_J(x-y,x-y). \end{equation} The natural trace is \begin{equation}\label{eq:tracecell} \tau(F) = \int_VF\,\frac{\mu_\omega}{(2\pi\lambda)^N}, \qquad \mu_\omega=\frac{\omega^N}{N!}. \end{equation} Let $\star_M$ be the Moyal product determined by $\omega$ and set \begin{equation}\label{eq:smoothing} T=\exp\left( \frac{\lambda}{2}\partial_{\bar a}\partial_a \right). \end{equation} Then~\cite[Theorem~5.2]{CC} \begin{equation}\label{eq:intertwineMoyal} T(F\star_MG)=TF\star TG. \end{equation} On the real form, $T$ is convolution with the Gaussian $\rho_{J,\lambda/2}$ of covariance $\frac{\lambda}{2}\Sigma_J$, whereas $T^2$ has the full cell covariance $\lambda\Sigma_J$. Thus $\rho_{J,\lambda/2}$ is the convolution square root of the cell density. This half-cell Gaussian will subsequently appear as the ordering prior. We use the unital $\star$-algebra $\mathcal A_J$ generated by the affine-unitary Gaussian kernels \begin{equation}\label{eq:AJ} \exp\left[ \frac1\lambda \bigl( \bar w^TMz+\bar a^Tz+\bar w^Tb+c \bigr) \right] \end{equation} occurring below. Their products follow directly from \eqref{eq:star}; in particular, \begin{equation}\label{eq:taylorstar} e^P\star G = e^P G\bigl( \bar w,z+\lambda\partial_{\bar w}P \bigr) \end{equation} whenever the indicated substitution remains in this class. 

\subsection{Translations and the Heisenberg group} The Hamiltonian of translation by $u\in V$ is \begin{equation}\label{eq:hu} h_u(x)=\omega(u,x) =i\bigl(\bar w^Tu-z^T\bar u\bigr), \qquad X_{h_u}=u, \qquad \{h_u,h_v\}=\omega(u,v). \end{equation} The last identity is absorbed into the Heisenberg algebra \[ \mathfrak h(V)=V\oplus\mathbb R\mathbf1, \qquad [u,v]=\omega(u,v)\mathbf1, \qquad h_{\mathbf1}=1. \] Its group $H(V)=V\times\mathbb R$ has multiplication \begin{equation}\label{eq:law} (u,t)(v,s) = \left( u+v,t+s+\frac12\omega(u,v) \right). \end{equation} With
\[
 (r(X)f)(g)=\left.\frac{d}{d\varepsilon}\right|_{0}f(ge^{\varepsilon X}),
 \qquad
 (l(X)f)(g)=\left.\frac{d}{d\varepsilon}\right|_{0}f(e^{-\varepsilon X}g),
\]
the invariant derivatives at $g=(u,t)$ are
\begin{equation}\label{eq:rl}
 r(w)=\partial_w+\frac12\omega(u,w)\partial_t,
 \qquad
 l(w)=-\partial_w+\frac12\omega(u,w)\partial_t,
 \qquad
 r(\cen)=-l(\cen)=\partial_t.
\end{equation} For \[ e_u=e^{\frac{i}{\lambda}h_u}, \] one has \begin{equation}\label{eq:planewaves} e_u\star_Me_v = e^{\frac{i}{2\lambda}\omega(u,v)}e_{u+v}, \qquad Te_u=D_J(u)e_u, \qquad D_J(u)= \exp\left[-\frac{g_J(u,u)}{4\lambda}\right]. \end{equation} Consequently, \begin{equation}\label{eq:hJ} e_u\star e_v = \exp\left[-\frac{h_J(u,v)}{2\lambda}\right]e_{u+v}, \qquad h_J=g_J-i\omega. \end{equation} The multiplier $D_J$ is the characteristic function of $\rho_{J,\lambda/2}$.
\subsection{Positive polarization and the Gaussian vacuum} \label{sec:poslag} The equations defined by a positive Lagrangian have a one-dimensional space of square-integrable solutions. In a Schr\"odinger realization they reduce to \[ \left(\frac{\partial}{\partial x_j}+\frac{x_j}{\lambda}\right) \Omega=0, \] and hence select the Gaussian vacuum line \[ \mathbb C\exp\left[-\frac{|x|^2}{2\lambda}\right]. \] Equivalently, $D_J$ is the unique normalized function on $H(V)$ with the prescribed central character that is annihilated by the right derivatives along $L_J$. The overlap of two vacuum lines contains a determinant square root, \[ \langle\Omega_1,\Omega_2\rangle^2 = c\, \det_{\mathbb C}(1-T_1\bar T_2)^{-1}, \qquad c>0, \] where $T_1,T_2$ are the points of the Siegel disc representing the two cells \cite[\S9]{Ste}. Because its sign cannot be chosen globally and continuously on $Sp(V,\omega)$, the vacuum lines transform under the metaplectic double cover. The same square root will appear below in the $\det^{-1/2}$ factor associated with symmetric ordering. 

 \subsection{Rotations, squeezes, and invariant cells} A compact symplectic group preserves at least one covariance cell. \begin{proposition}\label{prop:fix} Let $K\subset Sp(V,\omega)$ be compact. \begin{enumerate} \item There exists a compatible $J$ such that $K\subset U(V,\omega,J)$. \item The $K$-invariant cells form a totally geodesic submanifold of the Siegel space, with tangent space $\mathfrak p_J^K$. \end{enumerate} \end{proposition} \begin{proof} Average a positive quadratic form over $K$. The polar part of the resulting skew operator determines a compatible complex structure commuting with $K$. The fixed-point set of an isometric group action on the Siegel space is totally geodesic, and its tangent space at $J$ is $\mathfrak p_J^K$. \end{proof} Fix such a $J$. For $A\in\mathfrak k=\operatorname{Lie}K$, let $P_A$ be its anti-Hermitian action on $V_J$. Then \begin{equation}\label{eq:HA} H_A(\bar w,z) = i\bar w^TP_Az = iZ_A\Phi_J, \qquad Z_A=(P_Az)^a\partial_a. \end{equation} The central circle is generated by \[ H_0=\Phi_J. \] The cell stabilizer has the equivalent characterization \cite[Theorem~6.2]{CC} \begin{equation}\label{eq:rotationequiv} A\in\mathfrak k_J \quad\Longleftrightarrow\quad A\Sigma_J+\Sigma_JA^T=0 \quad\Longleftrightarrow\quad \frac{i}{\lambda}[H_A,F]_\star=\{H_A,F\}. \end{equation} Thus rotations are inner symmetries of one cell algebra. A component in $\mathfrak p_J$ instead transports the algebra to the squeezed cell \[ J_t=e^{tA}Je^{-tA}. \]
  \subsection{The affine unitary group and its moment map} Let $K\subset U(V,\omega,J)$ and define \[ G_J=(K\ltimes V)\times\mathbb R \] with multiplication \begin{equation}\label{eq:affinelaw} (k,u,t)(k',u',t') = \left( kk',u+ku', t+t'+\frac12\omega(u,ku') \right). \end{equation} For $X=(A,u,s)\in\mathfrak g_J$, put \begin{equation}\label{eq:affineham} h_X=H_A+h_u+s \end{equation} and \begin{equation}\label{eq:ZX} Z_X=(P_Az+u)^a\partial_a, \qquad \bar Z_X= (\overline{P_A}\bar w+\bar u)^{\bar a} \partial_{\bar a}. \end{equation} Then \begin{equation}\label{eq:goodobs} h_X=i\bigl(Z_X\Phi_J-\chi_X\bigr), \qquad \chi_X=z^T\bar u+is, \qquad X_{h_X}=Z_X+\bar Z_X. \end{equation} The moment map is \begin{equation}\label{eq:momentmap} \langle\mu(x),X\rangle=h_X(x). \end{equation} Its quadratic part is normalized by $\mu|_{\mathfrak k}(0)=0$. Any other infinitesimal equivariant normalization differs by an element of \[ \bigl(\mathfrak k/[\mathfrak k,\mathfrak k]\bigr)^* \simeq H^1(\mathfrak k;\mathbb R). \] For connected compact $K$, such a functional integrates to a character when the corresponding integrality condition holds. Its value at the vacuum is the zero-point shift. This movable one-cocycle is distinct from the non-removable Heisenberg cocycle $\{h_u,h_v\}=\omega(u,v)$.
  \subsection{Cell idempotents and the Fock module} \label{sec:fockmod} For $x\in V$, define \begin{equation}\label{eq:rhox} \rho_x = \exp\left[-\frac{\mathcal D_J(\,\cdot\,,x)}{\lambda}\right], \qquad \rho_0=\Omega_{J,\lambda}=e^{-\Phi_J/\lambda}. \end{equation} Equation~\eqref{eq:taylorstar} gives \begin{equation}\label{eq:rho0} \rho_x\star F=F(\bar w,x)\rho_x, \qquad F\star\rho_x=F(\bar x,z)\rho_x, \qquad \rho_x\star F\star\rho_x=F(\bar x,x)\rho_x. \end{equation} Hence \begin{equation}\label{eq:rhoidempotent} \rho_x^*=\rho_x, \qquad \rho_x\star\rho_x=\rho_x, \qquad \tau(\rho_x)=1, \qquad \tau(\rho_x\star F)=F(\bar x,x). \end{equation} The cells resolve the unit: \begin{equation}\label{eq:resolution} \int_V\rho_x\, \frac{\mu_\omega(x)}{(2\pi\lambda)^N}=1. \end{equation} The left ideal \begin{equation}\label{eq:leftideal} \{F:F\star\rho_0=F\} = \mathcal O_J\Omega_{J,\lambda} \end{equation} is the Fock module of~\cite[Theorem~7.3]{CC}. If $F=a\Omega_{J,\lambda}$ and $G=b\Omega_{J,\lambda}$, then \[ G^*\star F=\langle a,b\rangle\rho_0, \] where \begin{equation}\label{eq:fockinner} \langle a,b\rangle = \tau(G^*\star F) = \sum_\alpha \frac{\lambda^{|\alpha|}}{\alpha!} \partial^\alpha a(0) \overline{\partial^\alpha b(0)} = \int_Va\bar b\,\rho_{J,\lambda}. \end{equation} Its completion is the Fock space $\mathcal F_{J,\lambda}$, on which the cell algebra acts by left star multiplication. The classical amplitude realization of~\cite[Theorem~7.5]{CC} is the isometric embedding \begin{equation}\label{eq:koopmanembedding} a\Omega_{J,\lambda} \longmapsto a\sqrt{\rho_{J,\lambda}} \in L^2(V,\mu_\omega). \end{equation} Thus the Fock module is a polarized subspace of the Koopman space associated with the Gaussian cell, not an independently postulated state space. The coherent vector at $x$ is \begin{equation}\label{eq:ex} e_x = e^{-\|x\|^2/2\lambda} e^{\Phi_J(\bar x,z)/\lambda} \Omega_{J,\lambda}, \end{equation} and satisfies \begin{equation}\label{eq:coherentprojector} e_x\star e_x^*=\rho_x, \qquad e_x^*\star e_x=\rho_0. \end{equation} After constructing the star exponential, \[ e_x=E(x)\star\rho_0, \qquad \pi(g)=\operatorname{Op}(E(g)). \] The representation so obtained has central character $\pi(0,t)=e^{it/\lambda}$ and, by Stone--von Neumann, is the corresponding irreducible representation of $H(V)$. In summary, \begin{equation}\label{eq:section2summary} \begin{gathered} \text{balanced covariance} \longleftrightarrow \text{positive polarization} \longleftrightarrow \text{cell star product},\\ \rho_x\star\rho_x=\rho_x, \qquad \tau(\rho_x\star F)=F(x), \qquad \{F:F\star\rho_0=F\} = \mathcal O_J\Omega_{J,\lambda}. \end{gathered} \end{equation} The present paper begins with the remaining freedom in the star exponential: we shall interpret it as a prior and show that the positive cell polarization selects its Gaussian member.

\section*{List of symbols}\addcontentsline{toc}{section}{List of symbols}
\label{sec:symbols}

For reference we collect the notation; the section where a symbol is
introduced is given on the right, and many are defined only later. The letter
$\lambda$ always denotes the resolution scale; $\lambda_w$ and $\lambda'$ are
used locally in Corollary~\ref{cor:polar} and in Appendix~\ref{sec:rkhs}. The
letter $\tau$ always denotes the trace and $\beta$ an inverse temperature.

\newcommand{\symhead}[1]{\multicolumn{3}{@{}l}{\emph{#1}}\\[1pt]}
\begin{center}
\renewcommand{\arraystretch}{1.22}
\small
\begin{tabular}{@{}p{0.2\textwidth}p{0.62\textwidth}p{0.1\textwidth}@{}}
\toprule
\symhead{The cell}
$(V,\omega)$, $N$ & linear symplectic space of dimension $2N$ & \S\ref{sec:conv}\\
$J$, $g_J$, $\Sigma_J$ & compatible complex structure, metric $g_J(u,v)=\omega(u,Jv)$, covariance $\Sigma_J=g_J^{-1}$ & \S\ref{sec:conv}\\
$\lambda$ & resolution scale of the cell (inverse central charge) & \S\ref{sec:conv}\\
$V_J$, $\mathcal O_J$ & $V$ as a complex vector space via $J$; holomorphic functions on $V_J$ & \S\ref{sec:conv}\\
$z$, $\wb$; $x$ & holomorphic coordinates and their independent conjugates on the double; a point of $V$ & \S\ref{sec:conv}\\
$\mathcal A_J$ & unital $\star$-algebra generated by the affine Gaussian kernels used below & \eqref{eq:AJ}\\
$\Phi_J$ & K\"ahler potential $\wb^{\T}z$ & \eqref{eq:star}\\
$\mathcal D_J(x,y)$ & Calabi's diastasis $\tfrac12g_J(x-y,x-y)$ & \eqref{eq:diast}\\
$\mu_\omega$, $\tau$ & Liouville measure $\omega^{N}/N!$; trace $\tau(F)=\int_VF\,\mu_\omega/(2\pi\lambda)^{N}$ & \S\ref{sec:conv}\\
$\rho_{J,\lambda}$, $\rho_{J,\lambda/2}$ & Gaussian densities of covariance $\lambda\Sigma_J$ (the cell) and $\tfrac\lambda2\Sigma_J$ & \S\ref{sec:conv}\\
\midrule
\symhead{Star products}
$\st$ & star product of the cell (normal ordering) & \eqref{eq:star}\\
$\st_M$ & Moyal product (symmetric ordering) & \S\ref{sec:conv}\\
$\st_D$, $T_D$ & ordering with ordering function $D$ (Cohen kernel); Fourier multiplier $T_De_u=D(u)e_u$ & \eqref{eq:starD}\\
$T$ & Gaussian smoothing $\exp(\tfrac\lambda2\partial_{\bar a}\partial_a)$, $T(F\st_MG)=TF\st TG$ & \S\ref{sec:conv}\\
$\{\,,\}$, $[\,,]_\st$ & Poisson bracket; star commutator, $[F,G]_\st=-i\lambda\{F,G\}+O(\lambda^{2})$ & \S\ref{sec:conv}\\
$F^{*}$ & involution $F^{*}(\wb,z)=\overline{F(\zb,\bar{\bar w})}$ & \S\ref{sec:conv}\\
$\Op(F)$ & left star multiplication by $F$ on the Fock space & \S\ref{sec:conv}\\
\midrule
\symhead{Groups, algebras, Hamiltonians}
$\HV$, $\h(V)$, $Z$, $\cen$ & Heisenberg group $V\times\R$, its algebra, its centre, the central generator & \eqref{eq:law}\\
$K$, $\kk$ & compact group of rotations preserving $J$, $K\subset U(V,\omega,J)\cong U(N)$, and its Lie algebra & \S\ref{sec:conv}\\
$G_J$, $\g_J$ & affine unitary group $(K\ltimes V)\times\R$ of the cell $J$ and its Lie algebra; depends on $J$ through $K$, and $G_{SJS^{-1}}=SG_JS^{-1}$ & \S\ref{sec:conv}\\
$\kk_J$, $\pp_J$ & Cartan splitting of $\mathfrak{sp}(V,\omega)$ at $J$: rotations and squeezes & \S\ref{sec:conv}\\
$h_u$, $e_u$ & Hamiltonian $\omega(u,\cdot)$ of the translation by $u$; plane wave $e^{\frac i\lambda h_u}$ & \eqref{eq:hu}\\
$H_A$, $P_A$ & quadratic Hamiltonian $\tfrac12\omega(Ax,x)=i\,\wb^{\T}P_Az$ of $A\in\kk$ & \S\ref{sec:conv}\\
$H_0$ & central Hamiltonian $\wb^{\T}z$ (the Casimir; oscillator) & \S\ref{sec:conv}\\
$h_X$, $Z_X$, $\bar Z_X$ & Hamiltonian of $X\in\g_J$; holomorphic and antiholomorphic halves of its vector field & \S\ref{sec:conv}\\
$\mu$ & moment map, $\pair{\mu(x)}{X}=h_X(x)$ & \S\ref{sec:conv}\\
$r(X)$, $l(X)$ & derivatives along $g\mapsto ge^{\varepsilon X}$ and $g\mapsto e^{-\varepsilon X}g$ & \eqref{eq:rl}\\
$\Ad^{*}$, $F_x$, $\Oo$ & coadjoint representation; the point $\pair{F_x}{(u,t)}=h_u(x)+t$; coadjoint orbit & \S\ref{sec:kirillov}\\
$\mu_L$, $\mu_R$, $\Lambda$ & moment maps of $T^{*}G$; spherical Lagrangian $Z\times V$ & \S\S\ref{sec:kirillov}, \ref{sec:shadow}\\
\bottomrule
\end{tabular}
\end{center}

\begin{center}
\renewcommand{\arraystretch}{1.22}
\small
\begin{tabular}{@{}p{0.2\textwidth}p{0.62\textwidth}p{0.1\textwidth}@{}}
\toprule
\symhead{Star exponentials and characters}
$\Exp(X)$, $\exp_\st$ & star exponential of $\tfrac i\lambda a_X$ on the Lie algebra & \S\ref{sec:tour}\\
$E(g)$, $E_x(g)$ & star exponential on the group; its value at the point $x$ & \S\ref{sec:kahler}\\
$D(u)$, $D_J(u)$ & ordering function; $D_J(u)=e^{-g_J(u,u)/4\lambda}$ for the cell (not to be confused with the diastasis $\mathcal D_J(x,y)$) & \eqref{eq:planewaves}\\
$\Exp_M$, $\Exp_D$ & star exponentials of $\st_M$ and $\st_D$ & \S\ref{sec:prior}\\
$B$; $D_B$, $\st_B$, $T_B$ & ordering parameter in $\mathfrak{sp}(V,\omega)^{\C}$; Gaussian ordering function $e^{-H_B/2\lambda}$, its ordering and its intertwiner & \eqref{eq:DB}\\
$A_0$ & generator $-J$ of the central circle, $H_{A_0}=H_0$ & \S\ref{sec:gaussfam}\\
$B_\kk$, $B_\pp$; $C^{+}$ & components in $\kk_J\oplus\pp_J$; cone of positive Hamiltonians & \S\ref{sec:yoshioka}\\
$K_Y$ & Yoshioka's complex symmetric parameter, equivalent to $B$ & \S\ref{sec:gaussfam}\\
$\EE$ & Fronsdal's adapted Fourier transform & \eqref{tour:eq:EE}\\
$\chi_\lambda$ & character of the Heisenberg group at central charge $1/\lambda$ & \S\ref{sec:shadow}\\
$\mathfrak b_J$ & positive polarization $\{w-iJw\}\oplus\C\cen$ & \S\ref{sec:fronsdal}\\
$\rho_x$ & cell at $x$: the idempotent $e^{-\mathcal D_J(\cdot,x)/\lambda}$, $\tau(\rho_x\st F)=F(x)$ & \S\ref{sec:fockmod}\\
$L^{2}_\lambda(\HV)$, $\mathcal A^{2}_J$ & functions at central charge $1/\lambda$; elements with $\tau(F^{*}\st F)<\infty$ & \S\ref{sec:plancherel}\\
$\phi_F$, $\phi_J$ & $\phi_F(g)=\tau(F\st E(g))$; $\phi_J(g)=E(g)(0)$ & \S\ref{sec:plancherel}\\
$\mathcal H_p$, $\mathcal K_g$ & reproducing kernel space of an idempotent $p$; its kernel & Thm.~\ref{thm:rkhs}\\
$\widetilde E$, $\Psi$; $\varpi$ & star exponential on $Sp(V,\omega)$, its value at the vacuum; metaplectic representation $\Op(\widetilde E)$ & \S\ref{sec:metaplectic}\\
\midrule
\symhead{The Fock module and the levels}
$\Fock$, $\Omega_{J,\lambda}$ & Fock space of holomorphic functions; vacuum & \S\S\ref{sec:conv}, \ref{sec:fronsdal}\\
$e_x$ & coherent vector, the element of the Fock module with $e_x\st e_x^{*}=\rho_x$ & \S\ref{sec:fockmod}\\
$\pi$, $W(u)$ & $\pi(g)=\Op(E(g))$, the Schr\"odinger--Fock representation; Weyl operator $\pi(u,0)$ & \S\ref{sec:fockmod}\\
$m$, $\Pi_m$ & level; Poisson projector $e^{-H_0/\lambda}(H_0/\lambda)^{m}/m!$ & \eqref{eq:spectral}\\
$P_m$, $d_m$ & $\Sym^{m}\C^{N}$ and its projector; its dimension $\binom{m+N-1}{N-1}$ & \S\ref{sec:casimir}\\
$E^{(m)}$ & star exponential of the level $m$, a function on $\CP^{N-1}$ & \S\ref{sec:casimir}\\
$\chi_m$, $\varphi_m$ & character of $\Sym^{m}\C^{N}$; spherical function $\chi_m/d_m$ & \S\S\ref{sec:casimir}, \ref{sec:bochner}\\
\midrule
\symhead{Probability and statistics}
$\PP$, $\Var$ & expectation, variance & \S\ref{sec:primer}\\
$\nu_D$ & prior of an ordering: $\widehat{\nu_D}=D$ & Def.~\ref{def:prior}\\
$\delta_0$ & point mass at the origin: the sharp prior (Moyal) & \S\ref{sec:prior}\\
$p$, $\psi_p$, $\nu_p$ & ensemble on $V$; its positive-definite class function; its law on the levels & \S\ref{sec:bochner}\\
$k$ & ordering index: $0$ cell, $1$ Moyal, $2$ contravariant; shift $\det^{-k/2}$ & \S\ref{sec:order}\\
$\beta$, $\bar n$ & inverse temperature of a thermal prior; mean occupation (Planck) & \S\ref{sec:prior}\\
\bottomrule
\end{tabular}
\end{center}

\section{Star exponentials and Fronsdal's transform} \label{sec:tour} This section gives the general framework used below. It recalls how a coadjoint orbit, its star exponential, spherical functions and Fronsdal's adapted Fourier transform fit together. The statements needed below are proved explicitly for the flat cell in \S\S\ref{sec:kirillov}--\ref{sec:plancherel}.
\subsection{From a group to a phase space} Let $G$ be a connected Lie group with Lie algebra $\g$, and let \[ \Oo=\{\Ad_g^*\xi_0:g\in G\}\subset\g^* \] be a coadjoint orbit with Kirillov--Kostant--Souriau form \[ \omega_{\Oo}(X^\#,Y^\#)_\xi = \langle\xi,[X,Y]\rangle. \] Write \[ a_X(\xi)=\langle\xi,X\rangle, \qquad X\in\g. \] There are two standard routes from $G$ to $\Oo$. In Kirillov's construction, the action of $G\times G$ on $G$ lifts to $T^*G$, and symplectic reduction by one factor gives the coadjoint orbit. In Fronsdal's construction, the spherical functions of \[ G\simeq(G\times G)/\diag G \] are lifted from the group to the orbit by the star exponential. Its trace is the corresponding character, and its adapted Fourier transform sends convolution on $G$ to the star product on $\Oo$. For the Heisenberg group $\HV$, the orbit of nonzero central charge is the symplectic vector space $(V,\omega)$. On a covariance cell there is, in addition, the K\"ahler data $(J,\Phi_J,\mathcal D_J)$. Consequently the star exponential can be constructed directly from the K\"ahler potential, without first choosing a representation (Theorem~\ref{thm:potential}).
\subsection{Invariant star products and the star exponential} Let $\star$ be a star product on $\Oo$. It is invariant in Fronsdal's sense if \begin{equation}\label{tour:eq:inv} [a_X,f]_\star = -i\lambda\{a_X,f\}, \qquad X\in\g. \end{equation} Then \[ X\longmapsto\frac{i}{\lambda}a_X \] is a Lie algebra homomorphism into the star algebra. Its star exponential is \begin{equation}\label{tour:eq:Exp} \Exp(X) = \sum_{n\geq0}\frac1{n!} \left(\frac{i}{\lambda}\right)^n a_X^{\star n}, \qquad \partial_tE_t = \frac{i}{\lambda}a_X\star E_t, \quad E_0=1. \end{equation} Where it is defined on the group, it satisfies \begin{equation}\label{tour:eq:grouplaw} E(g_1)\star E(g_2)=E(g_1g_2), \qquad E(g)\star f\star E(g)^{-1}=f\circ g^{-1}. \end{equation} Thus the group is represented inside the star algebra, and conjugation by the star exponential implements the classical action. No Hilbert space is required for this construction. On the flat cell, star multiplication by an affine $J$-Hamiltonian is first order: \begin{equation}\label{tour:eq:transport} \frac{i}{\lambda}h_X\star F = \left( \frac{i}{\lambda}h_X-Z_X \right)F. \end{equation} The defining equation of the star exponential is therefore a transport equation along the holomorphic half $Z_X$ of the Hamiltonian vector field. This gives the potential formula of Theorem~\ref{thm:potential} and the explicit star exponential of $G_J$ in Theorem~\ref{thm:affine}.
\subsection{Fronsdal's adapted Fourier transform} For a function or measure $F$ on $G$, Fronsdal's adapted Fourier transform is \begin{equation}\label{tour:eq:EE} (\EE F)(\xi) = \int_G F(g)\,E(g^{-1})(\xi)\,dg. \end{equation} For unimodular $G$, the group law \eqref{tour:eq:grouplaw} gives \begin{equation}\label{tour:eq:intertwining} \EE(F_1*F_2) = \EE F_2\star\EE F_1, \qquad \EE\bigl(r(X)F\bigr) = \frac{i}{\lambda}a_X\star\EE F. \end{equation} Thus convolution becomes the star product and invariant differentiation becomes star multiplication by the moment map. Fronsdal's transform is the analogue of the ordinary Fourier transform in which the plane wave is replaced by the star exponential. For the Heisenberg group and the Moyal product it is the ordinary Fourier transform restricted to the orbit. For the cell product it is the same transform followed by multiplication by the Gaussian ordering function $D_J$; the precise Plancherel statement is Lemma~\ref{lem:phiA}. 

\subsection{Spherical functions and the character} The action \[ (g_1,g_2)\cdot h=g_1hg_2^{-1} \] identifies \[ G\simeq(G\times G)/\diag G. \] The diagonal bi-invariant functions are the class functions on $G$, and the spherical functions of this pair are their normalized joint eigenfunctions under the bi-invariant differential operators. For compact $G$ they are the normalized characters \[ \varphi_\pi(g)=\frac{\chi_\pi(g)}{d_\pi}. \] For the invariant star product corresponding to $\pi$, Fronsdal's fundamental relation is \begin{equation}\label{tour:eq:trace} \tau\bigl(E(g)\bigr)=\chi_\pi(g). \end{equation} Consequently, \begin{equation}\label{tour:eq:sphericaltransform} \tau(\EE F) = \int_G F(g)\chi_\pi(g^{-1})\,dg, \end{equation} up to the normalization of the spherical transform. The star exponential may therefore be viewed as a lift of the character from the group to the orbit. The trace does not determine this lift. It records only the orbit integral of $E(g)$ and is insensitive to changes away from the support of the character. The lift is further constrained by equivariance, the group law, the infinitesimal normalization \[ \left. \frac{d}{ds} E(e^{sX}) \right|_{s=0} = \frac{i}{\lambda}a_X, \] and, finally, by a polarization. The remaining freedom before the polarization is imposed is the ordering freedom studied below. 

\subsection{Polarization and the irreducible sector} \label{tour:polar} Let $\g_0\subset\g^\mathbb C$ be a polarization subalgebra and $\kappa$ a character of $\g_0$. Fronsdal's $\star$-polarization is the left ideal \begin{equation}\label{tour:eq:polarization} \mathcal X_\kappa = \left\{ f: f\star \left( \frac{i}{\lambda}a_X-\kappa(X) \right)=0 \ \text{for all }X\in\g_0 \right\}. \end{equation} It is stable under left star multiplication by $E(g)$ and hence carries a $\star$-representation of $G$. Fronsdal's transform identifies this ideal with the corresponding induced representation. If $G_0=\exp\g_0$ and \[ \mathcal H_{\mathrm{ind}} = \{ \Phi:\Phi(kg)=\kappa(k)\Phi(g),\ k\in G_0 \}, \] with right regular action $T(g)\Phi(g')=\Phi(g'g)$, then \begin{equation}\label{tour:eq:induced} \EE(T(g)\Phi) = E(g)\star\EE\Phi, \qquad \EE\Phi\star\frac{i}{\lambda}a_X = \kappa(X)\EE\Phi. \end{equation} Thus the inducing character becomes the $\star$-polarization character. On the cell, $\g_0$ is the positive polarization \[ \mathfrak b_J = \{w-iJw:w\in V\}\oplus\mathbb C\cen. \] The corresponding ideal is \[ \{F:F\star\rho_0=F\} = \mathcal O_J\Omega_{J,\lambda}, \] the Fock module. Section~\ref{sec:plancherel} shows that the same space is the GNS space of the cell and, on the group side, the reproducing-kernel space generated by the characteristic function $D_J$.
\subsection{The Heisenberg group and the ordering function} \label{tour:heis} For $\HV$, equivariance and the central equation determine the star exponential only up to a function $D$: \begin{equation}\label{tour:eq:heisfamily} E_x(u,t) = D(u) \exp\left[ \frac{i}{\lambda} \bigl(\omega(u,x)+t\bigr) \right], \qquad D(0)=1. \end{equation} All these lifts have the same trace, \begin{equation}\label{tour:eq:heistrace} \tau\bigl(E_D(u,t)\bigr) = (2\pi\lambda)^N\delta(u)e^{it/\lambda}, \end{equation} but they define different symbol calculi and need not have the same positivity properties. The function $D$ is the ordering function of Theorem~\ref{thm:lift}. For the cell polarization, the polarized equations select \begin{equation}\label{tour:eq:DJ} D_J(u) = \exp\left[-\frac{g_J(u,u)}{4\lambda}\right]. \end{equation} Equivalently, \begin{equation}\label{tour:eq:overlap} E_x(u,t) = \langle\pi(u,t)e_x,e_x\rangle, \qquad |D_J(u)| = |\langle e_{x+u},e_x\rangle| = e^{-\mathcal D_J(x,x+u)/2\lambda}. \end{equation} The ordering function is therefore the overlap of a cell with its translate. The full family \eqref{tour:eq:heisfamily} is classified in Section~\ref{sec:fronsdal}; Section~\ref{sec:prior} interprets $D$ as the characteristic function of a prior, and Corollary~\ref{cor:polar} proves that the positive polarization selects the Gaussian $D_J$.

\section{The orbit, the spherical system and its classical shadow} \label{sec:kirillov} This section identifies the phase space of the translations with a coadjoint orbit of the Heisenberg group and relates its spherical system to a Lagrangian submanifold of $T^*\HV$. The resulting phase is the classical precursor of the star exponential constructed in Section~\ref{sec:kahler}. 

\subsection{The phase space as a coadjoint orbit} Recall Kirillov's third description of a coadjoint orbit \cite[Ch.~1, \S2.3]{Kir}. Using left translations to identify $T^*G\simeq G\times\g^*$, the action \[ (a,b)\cdot g=agb^{-1} \] of $G\times G$ lifts to \[ (a,b)\cdot(g,F) = \bigl(agb^{-1},\Ad_b^*F\bigr), \] with moment maps \begin{equation}\label{eq:LRmoment} \mu_L(g,F)=\Ad_g^*F, \qquad \mu_R(g,F)=-F. \end{equation} Reduction by the right factor at a coadjoint orbit $\Oo$ yields $\Oo$ with its Kirillov--Kostant--Souriau form \begin{equation}\label{eq:KKS} \omega_{\Oo} \bigl(\ad_X^*F,\ad_Y^*F\bigr) = \pair{F}{[X,Y]}. \end{equation} We use this construction only to identify the classical phase space; the character will be recovered from the star exponential rather than by geometrically quantizing the orbit. For the translations of $(V,\omega)$, the Hamiltonians $h_u(x)=\omega(u,x)$ satisfy \[ \{h_u,h_v\}=\omega(u,v). \] Thus $u\mapsto h_u$ becomes a moment map only after adjoining the central cocycle $\omega$, namely after replacing $V$ by the Heisenberg algebra \[ \h(V)=V\oplus\R\cen, \qquad [u,v]=\omega(u,v)\cen. \] Write $F=(\xi,c)\in\h(V)^*=V^*\oplus\R$. From the group law \eqref{eq:law}, \begin{equation}\label{eq:coadjointHV} \Ad_{(v,r)}^*(\xi,c) = \bigl(\xi-c\,\omega(v,\cdot),c\bigr). \end{equation} For $c\neq0$, the coadjoint orbits are therefore the hyperplanes $c=\text{constant}$, and their stabilizer is the centre $Z=\{(0,t)\}$. \begin{proposition}\label{prop:orbit} The map \begin{equation}\label{eq:Fx} V\longrightarrow\h(V)^*, \qquad x\longmapsto F_x, \qquad \pair{F_x}{(u,t)} = \omega(u,x)+t, \end{equation} is an equivariant symplectomorphism from $(V,\omega)$ onto the coadjoint orbit \[ \Oo_1=\{F\in\h(V)^*:F(\cen)=1\}. \] More precisely, \[ \Ad_{(v,r)}^*F_x=F_{x+v}. \] The orbit of central charge $c>0$ is $(V,c\omega)$, equivalently the same orbit with resolution scale $\lambda/c$. \end{proposition} \begin{proof} Since \[ \Ad_{(v,r)^{-1}}(u,t) = \bigl(u,t-\omega(v,u)\bigr), \] one obtains \[ \pair{\Ad_{(v,r)}^*F_x}{(u,t)} = \omega(u,x)+\omega(u,v)+t = \pair{F_{x+v}}{(u,t)}. \] Under \eqref{eq:Fx}, the tangent vector $\ad_u^*F_x$ is the translation by $u$, and \eqref{eq:KKS} gives \[ \omega_{\Oo_1} \bigl(\ad_u^*F_x,\ad_v^*F_x\bigr) = \pair{F_x}{[u,v]} = \omega(u,v). \] The statement for central charge $c$ follows by scaling. \end{proof} Thus the cell scale is the inverse of the central charge: fixing the central character fixes the symplectic resolution of the orbit.
\subsection{The spherical system and its Lagrangian} \label{sec:shadow} The quotient \[ \HV\simeq(\HV\times\HV)/\diag\HV \] carries the conjugation action of $\HV$. At central character $1/\lambda$, its spherical system is \begin{equation}\label{eq:sphsystem} \varphi(kgk^{-1})=\varphi(g), \qquad \partial_t\varphi=\frac{i}{\lambda}\varphi. \end{equation} \begin{proposition}\label{prop:eig} The distributional solutions of \eqref{eq:sphsystem} are the multiples of \[ \delta(u)e^{it/\lambda}. \] With the trace normalization used below, the spherical function is the character \begin{equation}\label{eq:heischar} \chi_\lambda(u,t) = (2\pi\lambda)^N\delta(u)e^{it/\lambda}. \end{equation} \end{proposition} \begin{proof} The central equation gives \[ \varphi(u,t)=f(u)e^{it/\lambda}. \] Conjugation by $(v,r)$ sends $(u,t)$ to $(u,t+\omega(v,u))$, so invariance implies \[ \left( e^{\frac{i}{\lambda}\omega(v,u)}-1 \right)f(u)=0 \qquad(v\in V). \] Nondegeneracy of $\omega$ forces $f$ to be supported at $u=0$. The normalization is established in Theorem~\ref{thm:trace}. \end{proof} The classical counterpart of this system is obtained from the diagonal moment map on $T^*\HV$: \begin{equation}\label{eq:diagonalmm} \mu_L+\mu_R = \Ad_g^*F-F. \end{equation} At central charge one, its zero set consists of pairs for which $g$ stabilizes the orbit point. \begin{theorem}\label{thm:lagrangian} Let \begin{equation}\label{eq:Lambda} \Lambda = \bigl\{(g,F_x):g\in\Stab(F_x)\bigr\} = Z\times V \subset T^*\HV. \end{equation} Then: \begin{enumerate} \item $\Lambda$ is a closed Lagrangian submanifold. It is the characteristic variety of the spherical system \eqref{eq:sphsystem}. \item The diagonal action is \[ (v,r)\cdot\bigl((0,t),x\bigr) = \bigl((0,t),x+v\bigr), \] and hence \[ \Lambda/\diag\HV\simeq Z. \] The orbit variable reduces to one point, while the central stabilizer remains. \item Kirillov's phase \begin{equation}\label{eq:kirillovphase} \phi(g,x) = \pair{F_x}{\log g} = \omega(u,x)+t, \qquad g=(u,t), \end{equation} is a global nondegenerate generating function of $\Lambda$, with $x$ as the fibre variable. \end{enumerate} \end{theorem} \begin{proof} On the orbit $c=1$, equation \eqref{eq:diagonalmm} is equivalent to $u=0$, so its zero set is precisely $Z\times V$. This submanifold has dimension $2N+1$, half the dimension of $T^*\HV$. The canonical symplectic form vanishes on it because its group component is central and its fibre component is tangent to the orbit; hence $\Lambda$ is Lagrangian. The same equations are the principal symbols of \eqref{eq:sphsystem}. The quotient statement follows from Proposition~\ref{prop:orbit}. Finally, \[ d_x\phi=\omega(u,\cdot) \] vanishes exactly when $u=0$. Along this critical set, the derivative of $\phi$ in the group variable is $F_x$, so \eqref{eq:kirillovphase} generates $\Lambda$ nondegenerately. \end{proof} For a general Lie group, the phase $\pair{F}{\log g}$ generates the corresponding Lagrangian only locally, and Kirillov's character formula contains the Jacobian factor $j^{1/2}$. For $\HV$ the exponential map and the phase are global and $j\equiv1$; the character formula will therefore be exactly the trace of the Moyal star exponential. For the affine unitary group, the analogous classical set is the fixed-point correspondence \begin{equation}\label{eq:LambdaG} \Lambda_{G_J} = \{(g,x)\in G_J\times V:gx=x\}. \end{equation} Its restriction to $\HV$ is \eqref{eq:Lambda}; over $K$ its fibre at $x$ is the stabilizer $K_x$. Section~\ref{sec:kahler} constructs a star exponential whose modulus detects this set.
\section{The star exponential from the K\"ahler potential} \label{sec:kahler} A star exponential may be obtained from a representation and its symbol map, or from Fronsdal's differential equations and the group law. On the flat cell there is a more direct construction. Because the affine Hamiltonians are linear in each K\"ahler variable, star multiplication becomes transport along the holomorphic half of the Hamiltonian flow, and the K\"ahler potential integrates that transport explicitly.
\subsection{Star multiplication as holomorphic transport} \begin{lemma}\label{lem:transport} For $X\in\g_J$ and every $F$, \begin{equation}\label{eq:leftright} \frac{i}{\lambda}h_X\st F = \left( \frac{i}{\lambda}h_X-Z_X \right)F, \qquad F\st\frac{i}{\lambda}h_X = \left( \frac{i}{\lambda}h_X+\bar Z_X \right)F. \end{equation} Consequently, \begin{equation}\label{eq:exactderivation} \frac{i}{\lambda}[h_X,F]_\st = (Z_X+\bar Z_X)F = \{h_X,F\}_J. \end{equation} \end{lemma} \begin{proof} Since $h_X$ has bidegree at most $(1,1)$, the series \eqref{eq:star} stops after the first derivative: \[ h_X\st F = h_XF+ \lambda(\partial_{\bar a}h_X)\partial_aF, \qquad F\st h_X = h_XF+ \lambda(\partial_{\bar a}F)\partial_ah_X. \] Using \[ \partial_{\bar a}h_X = i(P_Az+u)^a, \qquad \partial_ah_X = -i(\overline{P_A}\wb+\bar u)^{\bar a}, \] gives \eqref{eq:leftright}; subtracting the two identities gives \eqref{eq:exactderivation}. \end{proof} Thus star multiplication by an affine $J$-Hamiltonian is a first-order operator. In particular, its star exponential is governed by a transport equation rather than by a genuinely infinite-order evolution.
\subsection{The potential formula} Let \[ E_t = \exp_\st\left(\frac{it}{\lambda}h_X\right) \] be the solution of \[ \partial_tE_t=\frac{i}{\lambda}h_X\st E_t, \qquad E_0=1. \] By Lemma~\ref{lem:transport}, \begin{equation}\label{eq:transportPDE} \partial_tE_t+Z_XE_t = \frac{i}{\lambda}h_XE_t. \end{equation} \begin{theorem}[Potential formula]\label{thm:potential} Let \[ h_X=i(Z_X\Phi_J-\chi_X), \] and let $\phi_s$ denote the holomorphic flow of $Z_X$ on $V_J$, acting on the variable $z$ while $\wb$ is fixed. Then \begin{align} \exp_\st\left(\frac{it}{\lambda}h_X\right)(\wb,z) &= \exp\left[ \frac{i}{\lambda} \int_0^t h_X\bigl(\wb,\phi_{-s}z\bigr)\,ds \right] \label{eq:charact}\\ &= \exp\left[ \frac1\lambda \left( \Phi_J(\wb,\phi_{-t}z)-\Phi_J(\wb,z) + \int_0^t\chi_X(\phi_{-s}z)\,ds \right) \right]. \label{eq:pot} \end{align} \end{theorem} \begin{proof} Write the right-hand side of \eqref{eq:charact} as $e^{I_t}$, where \[ I_t(\wb,z) = \frac{i}{\lambda} \int_0^t h_X(\wb,\phi_{-s}z)\,ds. \] Then \[ \partial_tI_t = \frac{i}{\lambda}h_X(\wb,\phi_{-t}z), \] whereas differentiation along $Z_X$ gives \[ Z_XI_t = -\frac{i}{\lambda} \left[ h_X(\wb,\phi_{-t}z)-h_X(\wb,z) \right]. \] Hence \[ \partial_tI_t+Z_XI_t = \frac{i}{\lambda}h_X(\wb,z), \] so $e^{I_t}$ solves \eqref{eq:transportPDE} and equals $1$ at $t=0$. Finally, \[ \frac{d}{ds} \Phi_J(\wb,\phi_{-s}z) = -(Z_X\Phi_J)(\wb,\phi_{-s}z), \] and $h_X=i(Z_X\Phi_J-\chi_X)$ gives \eqref{eq:pot}. \end{proof} The formula is an exact holomorphic-action formula: the antiholomorphic variable is a parameter, while the potential integrates the holomorphic half of the Hamiltonian flow. No representation or Hilbert space enters its derivation.
\subsection{Rotations and translations} For a rotation $g\in K$, the potential is invariant on the real form and $\chi_X=0$. The potential formula therefore becomes especially simple. \begin{corollary}[Rotations]\label{cor:K} For $g\in K$, define \begin{equation}\label{eq:EK} E(g)(\wb,z) = \exp\left[ \frac{ \Phi_J(\wb,g^{-1}z)-\Phi_J(\wb,z) }{\lambda} \right] = \exp\left[ \frac{\wb^T(g^{-1}-1)z}{\lambda} \right]. \end{equation} Then \[ E(e^{tA}) = \exp_\st\left(\frac{it}{\lambda}H_A\right), \qquad E(g_1)\st E(g_2)=E(g_1g_2), \] \[ E(g)^*=E(g^{-1}), \qquad E(g)\st F\st E(g^{-1})=F\circ g^{-1}. \] On the real form, \begin{equation}\label{eq:EKmodulus} |E(g)(x)|^2 = \exp\left[ -\frac{\mathcal D_J(x,gx)}{\lambda} \right]. \end{equation} \end{corollary} \begin{proof} Equation \eqref{eq:EK} is \eqref{eq:pot} with $\phi_{-t}=g^{-1}$ and $\chi_X=0$. For bilinear exponents, \[ e^{\wb^TMz/\lambda} \st e^{\wb^TM'z/\lambda} = e^{\wb^T(M+M'+M'M)z/\lambda}, \] which gives the group law. The involution and conjugation identities follow from unitarity and \eqref{eq:exactderivation}. Taking the real part of the exponent gives \eqref{eq:EKmodulus}. \end{proof} For translations, the potential is preserved only up to the pluriharmonic cocycle $\chi_u=z^T\bar u$. Its integral produces the Gaussian ordering factor. \begin{corollary}[Translations]\label{cor:transl} For $u\in V$, \begin{equation}\label{eq:Etransl} \begin{split} E(u) &:= \exp_\st\left(\frac{i}{\lambda}h_u\right)\\ &= \exp\left[ \frac{-\wb^Tu+\bar u^Tz}{\lambda} -\frac{\|u\|^2}{2\lambda} \right]. \end{split} \end{equation} On the real form, \begin{equation}\label{eq:Etranslreal} E(u)(x) = D_J(u)e^{\frac{i}{\lambda}\omega(u,x)}, \qquad D_J(u) = \exp\left[-\frac{g_J(u,u)}{4\lambda}\right]. \end{equation} Moreover, \[ E(u,t):=e^{it/\lambda}E(u) \] is a homomorphism of $\HV$ into the cell algebra, and \begin{equation}\label{eq:Etranslmodulus} |E(u)(x)|^2 = \exp\left[ -\frac{\mathcal D_J(x,x+u)}{\lambda} \right]. \end{equation} \end{corollary} \begin{proof} For a translation, \[ \phi_{-s}z=z-su, \qquad \chi_u(z)=z^T\bar u. \] Substitution in \eqref{eq:pot} gives \eqref{eq:Etransl}. On the real form, \[ \bar u^Tz-\zb^Tu=i\omega(u,x), \qquad \|u\|^2=\frac12g_J(u,u), \] which yields \eqref{eq:Etranslreal}. The Heisenberg group law follows from \eqref{eq:hJ}, and \eqref{eq:Etranslmodulus} follows from \eqref{eq:diast}. \end{proof} The contrast is useful: rotations preserve the potential and produce no Gaussian multiplier, whereas translations preserve it only up to a cocycle, whose integral is precisely $D_J$.
\subsection{The affine star exponential} The preceding formulas combine into the star exponential of the affine unitary group. \begin{theorem}[The affine group]\label{thm:affine} For $g=(k,u,t)\in G_J$, set \[ E(g)=e^{it/\lambda}E(u)\st E(k). \] Writing \[ g^{-1}z=k^{-1}(z-u), \] one has \begin{equation}\label{eq:Eaffine} E(g)(\wb,z) = \exp\left[ \frac{ \wb^T(g^{-1}z-z) +\bar u^Tz -\frac12\|u\|^2 +it }{\lambda} \right]. \end{equation} The map $E:G_J\to\mathcal A_J$ satisfies \begin{equation}\label{eq:Eaffinegroup} E(g_1)\st E(g_2)=E(g_1g_2), \qquad E(g)^*=E(g^{-1}), \end{equation} and, on the real form, \begin{equation}\label{eq:modulus} |E(g)(x)|^2 = \exp\left[ -\frac{\mathcal D_J(x,gx)}{\lambda} \right] \leq1. \end{equation} Equality holds exactly at the fixed points of $g$. \end{theorem} \begin{proof} Equation \eqref{eq:Eaffine} follows by applying \eqref{eq:star} to $E(u)\st E(k)$. Since \[ E(k)\st E(u')\st E(k^{-1}) = E(ku'), \] the product of two such elements reproduces the semidirect-product law of $G_J$, proving the first identity in \eqref{eq:Eaffinegroup}; the second follows from the corresponding identities for translations and rotations. On the real form, \[ \re\left[ \zb^Tg^{-1}z-\|z\|^2 +\bar u^Tz-\frac12\|u\|^2 \right] = -\frac12\|z-kz-u\|^2. \] Since $gx=kx+u$, this is $-\mathcal D_J(x,gx)/2$, which proves \eqref{eq:modulus}. \end{proof} Theorem~\ref{thm:affine} joins the classical and K\"ahler pictures. Its modulus equals one precisely on the fixed-point correspondence $\Lambda_{G_J}$ of \eqref{eq:LambdaG}; away from it, the kernel is damped by the diastasis between $x$ and $gx$. On the Heisenberg Lagrangian $\Lambda=Z\times V$, it reduces to \[ E(0,t)=e^{it/\lambda}, \] the exponential of Kirillov's phase. As $\lambda\to0$, the modulus concentrates on $\Lambda_{G_J}$ at the cell scale. \begin{remark}[Three equivalent constructions]\label{rem:indep} The formula \eqref{eq:Eaffine} was derived directly from $(\Phi_J,Z_X,\chi_X)$. A posteriori it agrees with the other two constructions recalled in Section~\ref{sec:tour}: by \eqref{eq:rhoidempotent}, it is the Berezin symbol \cite{Ber} of the action on the Fock module, \[ E(g)(x) = \langle\pi(g)e_x,e_x\rangle; \] and by Theorem~\ref{thm:fronsdal}, it is the unique solution of Fronsdal's weight equations. The potential formula is therefore logically independent of the representation and, in the present construction, produces it. \end{remark}

\section{Fronsdal's equations and Fronsdal's family}\label{sec:fronsdal}

\subsection{The weight is the moment map}
Throughout this section $J$ is a fixed $K$-invariant complex structure, and
everything depends on it: the group $G_J=(K\ltimes V)\times\R$ of
\S\ref{sec:conv}, through the condition $K\subset U(V,\omega,J)$; the target
space $\mathcal A_J$ of \eqref{eq:AJ}, through the coordinates $(\wb,z)$ of
the K\"ahler double; and the equations below, through the splitting
$X_{h_X}=Z_X+\bar Z_X$ of the Hamiltonian field of $h_X$ into its
$J$-holomorphic and $J$-antiholomorphic halves. A different cell $J'=SJS^{-1}$
gives the conjugate group $G_{J'}$ and the transported star exponential
\eqref{eq:celltransportreview}.
\begin{theorem}[Weight equations]\label{thm:fronsdal}
The star exponential $E:G_J\to\mathcal A_J$ of Theorem~\ref{thm:affine} is the
unique map into $\mathcal A_J$ (in particular holomorphic in $(\wb,z)$) satisfying
\begin{equation}\label{eq:fronsdal}
r(X)E=\Big(\bar Z_X+\frac i\lambda h_X\Big)E,\qquad
l(X)E=\Big(Z_X-\frac i\lambda h_X\Big)E,\qquad E(e)=1\qquad(X\in\g_J).
\end{equation}
Consequently:
\begin{enumerate}
\item $(l(X)+r(X))E=(Z_X+\bar Z_X)E$: conjugation of $g$ is transport of the
phase-space point;
\item replacing the moment map on $\kk$ by $\mu+\lambda c$,
$c\in(\kk^{*})^{K}$, multiplies $E(g)$ by the character $e^{ic}(g)$ of $K$
(when it exists);
\item for the central generator, $r(\cen)E=\tfrac i\lambda E$, and
$r(A_0)E=\tfrac i\lambda H_0\st E$ on $K$: the Casimir equations are the
central character and the eigenvalue equation of $H_0$.
\end{enumerate}
\end{theorem}
\begin{proof}
$E(ge^{tX})=E(g)\st E(e^{tX})$ and $E(e^{-tX}g)=E(e^{-tX})\st E(g)$, with
Lemma~\ref{lem:transport}. Uniqueness: along each one-parameter subgroup the
second equation is the transport equation of Theorem~\ref{thm:potential}.
\end{proof}
These are Fronsdal's equations in the present situation. The inhomogeneous
term, the weight of his construction, is here the moment map
divided by the scale: \emph{the weight of the star exponential is
$\tfrac i\lambda\mu$}.

\emph{Weight, ordering and prior.} This is the main result announced in the
Introduction. The weight itself carries no choice: it is the moment map.
The ordering enters Fronsdal's construction through what the weight does
not determine. For the translations this is the ordering function $D$ which
Fronsdal himself introduces in his general solution for the Heisenberg group
\cite[Eq.~(43)]{Fr}; for the rotations it is the zero-point energy, a constant
added to the moment map. In the reading of \S\ref{sec:prior} these are where
the prior is chosen.
\begin{itemize}
\item \emph{Rotations.} Equivariance under $G_J$ leaves only the constant $c$ of
(2), a character of $K$: the zero-point energy, since $E(g)(0)=1$ for $g\in K$
when $\mu|_\kk(0)=0$. Changing the ordering of the quadratic Hamiltonians shifts
the moment map by such a constant, $T^{k}H_A=H_A+\tfrac{k\lambda}2\tr C_A$, and
multiplies the star exponential by $\det(g)^{-k/2}$
(Proposition~\ref{prop:order}). The cell ordering ($k=0$) gives the
unshifted highest weights, the Moyal ordering ($k=1$) the half-form shift
$m+\tfrac N2$, the contravariant one ($k=2$) the shift $m+N$; in Section~\ref{sec:prior} these are
the Gaussian prior of the cell, the sharp prior, and a deconvolution.
\item \emph{Translations.} Here the constant is absorbed in the central
character, and the freedom is a function. If only the central equation and
equivariance are imposed, the solutions are Fronsdal's family
$D(u)e^{\frac i\lambda(\omega(u,x)+t)}$ with an arbitrary ordering function $D$
(Theorem~\ref{thm:lift}), and
$D$ is the characteristic function of the prior $\nu_D$ of
Definition~\ref{def:prior}. The full equations \eqref{eq:fronsdal}, in which
the weight acts through the holomorphic and antiholomorphic halves $Z_X$,
$\bar Z_X$ of the Hamiltonian field, select $D=D_J$
(Corollary~\ref{cor:polar}): the Gaussian prior of the cell.
\end{itemize}
Thus ``the weight is the moment map'' fixes the classical part of the
construction. What it leaves open is exactly the ordering: Fronsdal's
ordering function on the translations and the zero-point energy on the
compact symmetry. The statistical content of that choice is the subject of
\S\ref{sec:prior}.

\subsection{Fronsdal's family: equivariant lifts of the character}
Without the polarization equations the star exponential of the translations
is not unique.

\begin{theorem}[Fronsdal's family]\label{thm:lift}
Let $E:V\times\HV\to\C$, $(x,g)\mapsto E_x(g)$, be continuous with
\begin{enumerate}
\item[(i)] $E_x(e)=1$;
\item[(ii)] $E_{k\cdot x}(kgk^{-1})=E_x(g)$ for all $k\in\HV$;
\item[(iii)] $\partial_tE_x=\tfrac i\lambda E_x$.
\end{enumerate}
Then there is a unique continuous $D:V\to\C$ with $D(0)=1$ and
\begin{equation}\label{eq:HeisExp}
E_x(u,t)=D(u)\,\exp\Big[\frac i\lambda\big(\omega(u,x)+t\big)\Big].
\end{equation}
Conversely every such $D$ defines a solution. The normalization
$\tfrac{d}{ds}|_0E_x(e^{sX})=\tfrac i\lambda h_X(x)$ holds iff $dD_0=0$, and the
lift is equivariant under $K$ iff $D\circ k=D$.
\end{theorem}
\begin{proof}
By (iii), $E_x(u,t)=e^{it/\lambda}E_x(u,0)$. For $k=(v,0)$,
$kgk^{-1}=(u,t+\omega(v,u))$ and $k\cdot x=x+v$, so (ii) reads
$E_{x+v}(u,0)e^{-\frac i\lambda\omega(u,x+v)}=E_x(u,0)e^{-\frac i\lambda\omega(u,x)}$.
The action is transitive, so this function of $u$ does not depend on $x$.
\end{proof}
This is Fronsdal's general invariant solution for the Heisenberg group
\cite[Eq.~(43)]{Fr}. The spherical data alone do not determine the lift: it
is parametrized by a function on the directions transverse to the
stabilizer. We call $D$ the \emph{ordering function}. It is Agarwal and
Wolf's filter function \cite{AW70}, and in time--frequency analysis it is the
kernel of Cohen's class of phase-space distributions \cite{Coh66}, often
called the \emph{Cohen kernel}.

\begin{proposition}\label{prop:starD}
Let $D$ be smooth, nowhere zero and slowly increasing with $D^{-1}$, and
$T_D$ the Fourier multiplier $T_De_u=D(u)e_u$. Then
\begin{equation}\label{eq:starD}
f\st_Dg:=T_D\big(T_D^{-1}f\st_MT_D^{-1}g\big),\qquad
e_u\st_De_v=\frac{D(u+v)}{D(u)D(v)}\,e^{\frac{i}{2\lambda}\omega(u,v)}\,e_{u+v},
\end{equation}
is an associative product, invariant under translations and, if $dD_0=0$,
invariant in Fronsdal's sense \cite[Eq.~(15)]{Fr}: $h_u\st_Df-f\st_Dh_u=-i\lambda\{h_u,f\}$. Its star
exponential is \eqref{eq:HeisExp}. For $D=1$ it is the Moyal product and for
$D=D_J$ the cell product.
\end{proposition}
\begin{proof}
$T_D$ commutes with translations; if $dD_0=0$ then $T_Dh_u=h_u$ and
$\{h_u,\cdot\}$ is a constant vector field commuting with $T_D$. Finally
$\exp_{\st_D}(\tfrac i\lambda h_u)=T_De_u=D(u)e_u$, and the last statement is
\eqref{eq:planewaves}.
\end{proof}
The group law fixes the cocycle $e^{\frac i{2\lambda}\omega}$ but not $D$:
$D(u+v)/D(u)D(v)$ is a coboundary, which changes the ordering and not the
central extension.

\subsection{Gaussian ordering functions: Yoshioka's parametrization}\label{sec:gaussfam}
Among the ordering functions of Theorem~\ref{thm:lift}, the Gaussian ones form a
family that contains every ordering used in this paper. Omori, Maeda,
Miyazaki and Yoshioka \cite{OMMY05,OMMY14,Yos17} study it as the products
$f\ast_{\Lambda}g=f\exp\big(\tfrac{i\hbar}2\overleftarrow\partial\Lambda\overrightarrow\partial\big)g$
with $\Lambda=J_0+K_Y$, where $J_0$ is the fixed Poisson matrix and $K_Y$ is an
\emph{arbitrary complex symmetric matrix}. We write their parameter in
Lie-algebraic form.

A symmetric bilinear form on $V^{\C}$ is the same thing as an element of the
complexified symplectic algebra: every quadratic function is
$H_B(x)=\tfrac12\omega(Bx,x)$ for a unique $B\in\mathfrak{sp}(V,\omega)^{\C}$, and
$H_B(u+v)=H_B(u)+H_B(v)+\omega(Bu,v)$.
\begin{definition}\label{def:gaussord}
For $B\in\mathfrak{sp}(V,\omega)^{\C}$ the \emph{Gaussian ordering} $\st_B$ is the
ordering $\st_D$ of Proposition~\ref{prop:starD} with ordering function
\begin{equation}\label{eq:DB}
D_B(u)=\exp\Big[-\frac{H_B(u)}{2\lambda}\Big],\qquad T_Be_u=D_B(u)\,e_u,\qquad
f\st_Bg=T_B\big(T_B^{-1}f\st_MT_B^{-1}g\big).
\end{equation}
\end{definition}
On polynomials $T_B$ is a differential operator of finite order, so $\st_B$ is
defined for every $B$; this is the setting of \cite{OMMY14}. With $\hbar=\lambda$,
Yoshioka's matrix $K_Y$ is $-i$ times the matrix of the quadratic form $H_B$,
read on $V^{*}$ through $\omega$ (up to the sign convention for the Poisson
tensor), and his intertwiners $I_{K_1}^{K_2}$ (between the parameters $K_1$, $K_2$) are the operators
$T_{B_2}T_{B_1}^{-1}$. We write $A_0=-J\in\kk_J$ for the generator of the central
circle, $H_{A_0}=H_0$. The orderings used in the paper are:
\begin{center}
\renewcommand{\arraystretch}{1.2}
\small
\begin{tabular}{@{}lll@{}}
\toprule
$B$ & ordering & prior $\nu_B$\\
\midrule
$0$ & Moyal (symmetric) & $\delta_0$\\
$A_0=-J$ & cell (normal, Wick) & $\rho_{J,\lambda/2}$\\
$sA_0$, $s\in\R$ & $s$-ordering \cite{CG}; $k=1-s$ in \S\ref{sec:order} & Gaussian for $s>0$\\
$\coth(\beta)\,A_0$ & thermal & covariance $\coth(\beta)\tfrac\lambda2\Sigma_J$\\
$-A_0$ & contravariant (antinormal) & deconvolution\\
$SA_0S^{-1}$ & squeezed cell $J'=SJS^{-1}$ & $\rho_{J',\lambda/2}$\\
$iR$, $R^{2}=1$ & standard ordering of $V=L\oplus L'$ & complex Gaussian\\
\bottomrule
\end{tabular}
\end{center}
Here $S\in Sp(V,\omega)$, and in the last line $R\in\mathfrak{sp}(V,\omega)$ and
$L,L'$ are its eigenspaces, two transverse real Lagrangians.

\begin{lemma}\label{lem:gauss}
For $A,B\in\mathfrak{sp}(V,\omega)^{\C}$ and $u,v,w\in V^{\C}$:
\begin{enumerate}
\item $e_u\st_Be_v=\exp\Big[-\dfrac{\omega(Bu,v)-i\,\omega(u,v)}{2\lambda}\Big]\,e_{u+v}$;
\item $T_BH_A=H_A-\dfrac\lambda4\,\tr(BA)$, the trace being taken on $V$;
\item $F\st_Bh_w=F\,h_w$ for all $F$ if and only if $Bw=-iw$, and
$h_w\st_BF=h_w\,F$ for all $F$ if and only if $Bw=iw$;
\item for $S\in Sp(V,\omega)$, $S_*$ maps $\st_B$ to $\st_{SBS^{-1}}$; in particular
$\st_B$ is covariant under $S$ if and only if $SBS^{-1}=B$.
\end{enumerate}
\end{lemma}
\begin{proof}
(1) is \eqref{eq:starD} with
$D_B(u+v)/D_B(u)D_B(v)=e^{-\omega(Bu,v)/2\lambda}$. (2) $T_B$ is the exponential
of a constant-coefficient operator of second order whose symbol on $e_u$ is
$-H_B(u)/2\lambda$; applied to a quadratic function it adds the full
contraction of the two quadratic forms, which is $-\tfrac\lambda4\tr(BA)$.
(3) Differentiate (1) at $v=\varepsilon w$, $\varepsilon=0$: one finds
$e_u\st_Bh_w=h_w\,e_u+\tfrac i2\big(\omega(Bu,w)-i\,\omega(u,w)\big)e_u$, and
$\omega(Bu,w)=-\omega(u,Bw)$; similarly on the left. (4)
$H_B\circ S^{-1}=H_{SBS^{-1}}$ and $S_*$ is an automorphism of $\st_M$.
\end{proof}
For $B=A_0$, (1) is \eqref{eq:hJ}, (2) is the shift $\tfrac\lambda2\tr C_A$ of
\S\ref{sec:order} (since $\tr(A_0A)=-2\tr C_A$ for $A\in\kk_J$), and (3) is the
$\st$-polarization of Corollary~\ref{cor:polar}: the solutions of $Bw=-iw$
are the vectors $w-iJw$.

\emph{Yoshioka and Fronsdal are Fourier dual.} The two descriptions of the
same ordering live on the two sides of a Fourier transform. Yoshioka's
parameter lives on phase space: $T_B$ is convolution with the Gaussian
functional $\nu_B$ whose covariance is, up to the factor $\lambda/2$, the matrix
$K_Y$. Fronsdal's description lives on the group: the ordering is the
ordering function $D_B=\widehat{\nu_B}$ of his family \eqref{eq:HeisExp}, and its
restriction to the rotations is the zero-point energy
(Lemma~\ref{lem:gauss}(2)). Whether the ordering is
positive is therefore a question of Bochner type about $D_B$, and it has a
different answer for each group structure carried by the directions $u$: on
the vector group $V$, positivity means that $\nu_B$ is a probability (a
\emph{prior}, \S\ref{sec:prior}); on $\HV$, that $D_B$ is the characteristic
function of a state (Remark~\ref{rem:twopos}); and for the Gelfand pair
$(U(N)\ltimes\HV,U(N))$, that its Bochner--Godement measure on the levels is
positive. The first two positivities are computed in
Theorem~\ref{thm:three}, and the level law in Theorem~\ref{thm:thermal}.

\subsection{The $\st$-polarization selects the cell}
\begin{corollary}[$\st$-polarization on the group]\label{cor:polar}
Let $\lambda_w:=h_w-i\,h_{Jw}=2i\,\wb^{\T}w$ (antiholomorphic) and
$\bar\lambda_w=h_w+i\,h_{Jw}=-2i\,z^{\T}\bar w$ (holomorphic). Extending
\eqref{eq:fronsdal} complex-linearly,
\begin{equation}\label{eq:weight}
\big(r(w)-i\,r(Jw)\big)E=\frac i\lambda\,\lambda_w\,E,\qquad
\big(l(w)+i\,l(Jw)\big)E=-\frac i\lambda\,\bar\lambda_w\,E,\qquad r(\cen)E=\frac i\lambda E .
\end{equation}
On $\HV$ and on the real form, these equations and $E(e)=1$ determine
$E_x(u,t)=D_J(u)\,e^{\frac i\lambda(\omega(u,x)+t)}$ uniquely.
\end{corollary}
\begin{proof}
For $X=w-iJw$, $\bar Z_X=0$; for $X=w+iJw$, $Z_X=0$. Conversely the third
equation gives $E_x=D(u)e^{\frac i\lambda(\omega(u,x)+t)}$, and by \eqref{eq:rl}
the first two become
$(\partial_w\mp i\,\partial_{Jw})(\log D+g_J(u,u)/4\lambda)=0$ for all $w$,
using $g_J(u,Jw)=-\omega(u,w)$.
\end{proof}
The right equations say that $E_x$ transforms under the positive polarization
$\mathfrak b_J=\{w-iJw\}\oplus\C\cen\subset\h(V)^{\C}$ by the character
$\tfrac i\lambda F_x|_{\mathfrak b_J}$ defined by the moment map.
They are the group form of Fronsdal's $\st$-polarization: by \eqref{eq:star},
$F\st\lambda_w=F\lambda_w$ for every $F$, and the sector
$\mathcal K^{\chi}_{J,\lambda}$ of \cite[Definition~7.1]{CC} is the translated
cell. In the Fock module $\mathcal O_J\,\Omega_{J,\lambda}$ of
\cite[Theorem~7.3]{CC},
\begin{equation}\label{eq:fockaction}
\frac i\lambda H_A\st(a\,\Omega_{J,\lambda})=-(Z_Aa)\,\Omega_{J,\lambda},\qquad
H_0\st(a\,\Omega_{J,\lambda})=\lambda\,(z^{b}\partial_ba)\,\Omega_{J,\lambda} :
\end{equation}
$K$ acts on holomorphic polynomials by $a\mapsto a\circ g^{-1}$, the vacuum is
invariant, and the eigenspace $H_0=\lambda m$ consists of the homogeneous
polynomials of degree $m$. The right polarization selects the module; the
left Casimir equation selects the level.

\subsection{Transport of the cell: the star exponential as an overlap amplitude}
Fronsdal's programme is to construct the representation inside the star
algebra, the states being the solutions of the $\st$-polarization conditions.
On a cell the fundamental polarized state is the Gaussian
$\rho_0=\Omega_{J,\lambda}=e^{-\Phi_J/\lambda}$ of \S\ref{sec:fockmod}, whose square root
$e^{-\Phi_J/2\lambda}$ is the amplitude of Remark~\ref{rem:accardi}; translated to
$x\in V$ it is the cell $\rho_x=e^{-\mathcal D_J(\,\cdot\,,x)/\lambda}$ centred at $x$.

\begin{proposition}[Transport of the cell]\label{prop:celltransport}
\begin{enumerate}
\item $\rho_x\st\rho_x=\rho_x$, $\tau(\rho_x)=1$, and $\tau(\rho_x\st F)=F(x)$ for
every $F$: the cell at $x$ is the pure state ``evaluation at $x$''.
\item For $g\in G_J$, $E(g)\st\rho_x\st E(g)^{*}=\rho_{gx}$: the group transports
the cell rigidly, centre and polarization together.
\item $E(g)(x)=\tau\big(\rho_x\st E(g)\big)$ and
$|E(g)(x)|^{2}=\tau(\rho_x\st\rho_{gx})=e^{-\mathcal D_J(x,gx)/\lambda}$: the star exponential
at $x$ is the overlap amplitude of the cell with its transport, and its
squared modulus is the transition probability between them.
\item The left ideal $\{F:F\st\rho_x=F\}$ is stable under left multiplication
by every $E(g)$. Conjugation by $E(g)$ transports the polarization data: if
$F\st(\tfrac i\lambda h_a-\kappa(a))=0$ for $a$ in a subalgebra
$\mathfrak b\subset\g_J^{\C}$ with character $\kappa$, then
$F'=E(g)\st F\st E(g)^{-1}$ satisfies
$F'\st(\tfrac i\lambda h_b-\kappa(\Ad_g^{-1}b))=0$ for $b\in\Ad_g\mathfrak b$.
\end{enumerate}
\end{proposition}
\begin{proof}
(1) is \eqref{eq:rho0} and \eqref{eq:rhoidempotent}. (2) By
Lemma~\ref{lem:transport} the inner derivation $\tfrac i\lambda[h_X,\cdot\,]_\st$ is the
classical one, so conjugation by $E(g)$ is $F\mapsto F\circ g^{-1}$ (for $K$ this is
Corollary~\ref{cor:K}), and $\rho_x\circ g^{-1}=\rho_{gx}$ because $g$ preserves the
diastasis. (3) follows from (1), (2) and \eqref{eq:modulus}. In (4) the first statement is associativity, and the second
follows from $E(g)\st h_a\st E(g)^{-1}=h_a\circ g^{-1}=h_{\Ad_ga}$, the
equivariance of the moment map.
\end{proof}
Thus the transport generated by a star exponential does not move
points; it moves cells, and the classical orbit is the trajectory of the
centre. In operator terms, $\pi(g)e_x$ is $e_{gx}$ up to a phase, and
$E(g)(x)=\langle\pi(g)e_x,e_x\rangle$. The scalar $E(g)(x)$ is the cocycle of this transport, a pure phase
(Kirillov's) on the fixed-point Lagrangian and of modulus $e^{-\mathcal D_J/2\lambda}$
elsewhere.

\subsection{Positivity of the cell product and the GNS construction}
The representation on which the star exponential acts can be recovered
from the algebra and one state, by the Gelfand--Naimark--Segal
construction. On the cell this is completely explicit.

\begin{proposition}[GNS on the cell]\label{prop:gns}
For every $F$ and every $x\in V$,
\begin{equation}\label{eq:positivity}
(F^{*}\st F)(x)=\sum_{\alpha}\frac{\lambda^{|\alpha|}}{\alpha!}\,\big|\partial^{\alpha}F(x)\big|^{2}\ \ge\ |F(x)|^{2},
\end{equation}
where $\partial^{\alpha}$ are the holomorphic derivatives. Hence evaluation at
$x$, $\varphi_x(F)=F(x)=\tau(\rho_x\st F)$, is a positive state of the cell
algebra. Its null space
$\mathcal N_x=\{F:\varphi_x(F^{*}\st F)=0\}=\{F:\partial^{\alpha}F(x)=0\ \forall\alpha\}$
is a left ideal containing the right $\st$-polarization ideal generated by
$\wb^{\bar a}-\bar x^{\bar a}$, and the GNS space is the Fock space: the class of
$F$ is the holomorphic Taylor series of $F$ at $x$, with the norm
$\sum_\alpha\lambda^{|\alpha|}\alpha!\,|c_\alpha|^{2}$ of
$f=\sum_\alpha c_\alpha(z-x)^{\alpha}$, the cyclic vector $[1]$ is the vacuum $e_x$, and
left star multiplication is the operator $\Op(F)$.
\end{proposition}
\begin{proof}
By \eqref{eq:star}, $F^{*}\st F=\sum_r\frac{\lambda^{r}}{r!}(\partial_{\bar a_1}\cdots\partial_{\bar a_r}F^{*})
(\partial_{a_1}\cdots\partial_{a_r}F)$, and on the real form
$\partial_{\bar a}F^{*}=\overline{\partial_aF}$. Collecting the $r!/\alpha!$ ordered
tuples that give the multi-index $\alpha$ gives \eqref{eq:positivity}. Right
multiplication by an antiholomorphic function is undeformed, so
$F\st(\wb^{\bar a}-\bar x^{\bar a})=F\,(\wb^{\bar a}-\bar x^{\bar a})$, whose holomorphic
derivatives vanish at $x$. For $f=\sum c_\alpha(z-x)^{\alpha}$ one has
$\partial^{\alpha}f(x)=\alpha!\,c_\alpha$, and
$\sum_\alpha\lambda^{|\alpha|}\alpha!\,|c_\alpha|^{2}$ is the norm of $f$ in the Fock space of
\S\ref{sec:conv}, in which $\|z^{\alpha}\|^{2}=\lambda^{|\alpha|}\alpha!$.
\end{proof}
Thus the polarization, the vacuum and the Fock space are all produced by
one positive functional of the star algebra, evaluation at a point, i.e.\
the trace against the cell $\rho_x$. The GNS null space is Fronsdal's
$\st$-polarization: the quotient by it keeps only the holomorphic data,
which is the content of \cite[Theorem~7.5]{CC}. Inequality
\eqref{eq:positivity} is stronger than positivity: the cell product
dominates the pointwise product, $F^{*}\st F\ge|F|^{2}$, with the excess an
explicit sum of squares weighted by the scale.

\subsection{Adapted Fourier transform and trace $=$ character}
\begin{definition}[Adapted Fourier transform~\cite{Fr}]
For $f$ a test function or measure on $\HV$,
$(\EE_Df)(x)=\int_{\HV}f(g)\,E_D(g^{-1})(x)\,dg$.
\end{definition}
Then, with $(f_1\ast f_2)(g)=\int f_1(h)f_2(h^{-1}g)\,dh$,
\begin{equation}\label{eq:intertw}
\EE_D(f_1\ast f_2)=(\EE_Df_2)\st_D(\EE_Df_1),\qquad
\EE_D\big(r(X)f\big)=\tfrac i\lambda h_X\st_D\EE_Df ,
\end{equation}
by the substitution $g=hk$ and by differentiating
$E(e^{\varepsilon X}g^{-1})=E(e^{\varepsilon X})\st E(g^{-1})$. For $D=1$,
$\EE_M$ is the Euclidean Fourier transform composed with $\log$, restricted
to the orbit.

\begin{theorem}[Trace $=$ character]\label{thm:trace}
For every $D$ as in Proposition~\ref{prop:starD}, $\tau$ is a trace on $\st_D$
and, as distributions on $\HV$,
\begin{equation}\label{eq:trace}
\tau\big(E_D(u,t)\big)=(2\pi\lambda)^{N}\,\delta(u)\,e^{it/\lambda}=\chi_\lambda(u,t).
\end{equation}
\end{theorem}
\begin{proof}
$\int f\st_Mg\,\mu_\omega=\int fg\,\mu_\omega$ and
$\int T_Df\,\mu_\omega=D(0)\int f\,\mu_\omega$; then
$\int D(u)e^{\frac i\lambda\omega(u,x)}\mu_\omega(x)/(2\pi\lambda)^{N}=D(u)(2\pi\lambda)^{N}\delta(u)$.
\end{proof}
All members of Fronsdal's family have the same trace and are in this sense
physically equivalent~\cite{Fr}; they differ in their symbols and positivity.
An ordering function changes $E$ off the support $\{u=0\}$ of the character, i.e.\
off the projection of $\Lambda$. The Moyal kernel has modulus one everywhere
and does not see $\Lambda$; the cell kernel does, by \eqref{eq:modulus}. The
situation is summarized by the diagram
\begin{equation*}
\begin{tikzcd}[column sep=large,row sep=large]
(C^{\infty}_c(\HV),\ast) \arrow[r,"\EE_D"] \arrow[d,"\text{symbol}"'] &
(C^{\infty}(V),\st_D) \arrow[d,"\lambda\to0"] \\
C^{\infty}(T^{*}\HV) \arrow[r,"\text{reduce at }\Oo_1"'] & (C^{\infty}(V),\{\,,\})
\end{tikzcd}
\end{equation*}
in which the top arrow is the quantization of Kirillov's reduction.

\section{Fixing the Casimir: K\"ahler orbits and highest weights}\label{sec:casimir}

In this section $K=U(N)$ (or $SU(N)$) acting on $V_J=\C^{N}$. Its moment map is
$\mu(z)=z\zb^{\T}$, a rank-one Hermitian matrix. For $r>0$,
\[
\mu\big(\{|z|^{2}=r\}\big)=\Oo_r\cong\CP^{N-1},\qquad
\{|z|^{2}=r\}\to\Oo_r\ \text{ the Hopf fibration} :
\]
$\Oo_r$ is the reduction of $V$ by the central circle at $H_0=r$, with K\"ahler
form $r\,\omega_{FS}$, and the fibre of $\mu$ is the orbit of the circle
generated by $H_0$. Every invariant of $U(N)$ on $\mu(V)$ is a function of
$H_0$; for the quadratic Casimir $\mathcal C_2=\sum_{a,b}E_{ab}\st E_{ba}$,
$E_{ab}=\wb^{\bar a}z^{b}$, \eqref{eq:star} gives
\begin{equation}\label{eq:C2}
\mathcal C_2=H_0\st H_0+(N-1)\lambda H_0=\big(H_0+\tfrac{N\lambda}2\big)^{2}-\tfrac{N^{2}\lambda^{2}}4 .
\end{equation}
\emph{Fixing the Casimir is fixing the central quadratic Hamiltonian.}

\subsection{Spectral decomposition of the central star exponential}
By \eqref{eq:EK} with $g=e^{-i\theta}$,
\begin{equation}\label{eq:spectral}
\exp_\st\!\Big(\frac{i\theta}\lambda H_0\Big)=\exp\Big[\frac{H_0}{\lambda}(e^{i\theta}-1)\Big]
=\sum_{m\ge0}e^{im\theta}\,\Pi_m,\qquad
\Pi_m:=e^{-H_0/\lambda}\,\frac{(H_0/\lambda)^{m}}{m!} .
\end{equation}
\begin{proposition}\label{prop:proj}
The $\Pi_m$ are mutually orthogonal $\st$-idempotents with $\sum_m\Pi_m=1$,
$H_0\st\Pi_m=\lambda m\,\Pi_m$, and
\begin{equation}\label{eq:dim}
\tau(\Pi_m)=\int_0^{\infty}e^{-r/\lambda}\frac{(r/\lambda)^{m}}{m!}\,\frac{r^{N-1}dr}{(N-1)!\,\lambda^{N}}=\binom{m+N-1}{N-1}=:d_m .
\end{equation}
On the real form $\Pi_m(z)$ is the Poisson probability of $m$ with mean
$|z|^{2}/\lambda$.
\end{proposition}
\begin{proof}
Take Fourier coefficients in the group law
$E(e^{-i\theta})\st E(e^{-i\theta'})=E(e^{-i(\theta+\theta')})$ and in the equation
$\partial_\theta E=\tfrac i\lambda H_0\st E$. For the trace,
$d^{2N}z=\tfrac{\pi^{N}}{(N-1)!}r^{N-1}dr\,d\sigma$ with $r=|z|^{2}$.
\end{proof}
The spectrum $\lambda\N$, the projectors and the dimensions are read off from
the Fourier expansion of the star exponential, as in \cite{BFFLS,AT1}. The
Gaussian of the cell, $\Pi_0=e^{-H_0/\lambda}=\Omega_{J,\lambda}$, is the first
projector; the others are its Poisson companions.

\subsection{The Poisson decomposition}
\begin{theorem}[Gaussian weight $\Rightarrow$ K\"ahler orbits and highest weights]\label{thm:poisson}
For $g\in U(N)$ and $z\neq0$ put $\zeta=z/|z|$ and
\begin{equation}\label{eq:Em}
E^{(m)}_{[z]}(g):=\Big(\frac{\zb^{\T}g^{-1}z}{\zb^{\T}z}\Big)^{m}=(\bar\zeta^{\T}g^{-1}\zeta)^{m}.
\end{equation}
\begin{enumerate}
\item \emph{Decomposition.} $E(g)(z)=\sum_{m\ge0}\Pi_m(|z|^{2}/\lambda)\,E^{(m)}_{[z]}(g)$,
and $\Pi_mE^{(m)}(g)$ is the $m$-th Fourier coefficient of
$\theta\mapsto E(e^{-i\theta}g)$ along the central circle. Moreover
$(\Pi_mE^{(m)}(g_1))\st(\Pi_{m'}E^{(m')}(g_2))=\delta_{mm'}\Pi_mE^{(m)}(g_1g_2)$.
\item \emph{Orbit.} $E^{(m)}_{[z]}(g)$ depends only on $[z]\in\CP^{N-1}$, and
$E^{(m)}E^{(m')}=E^{(m+m')}$ pointwise.
\item \emph{K\"ahler construction.} With the Fubini--Study potential in
homogeneous coordinates, $\Phi_{FS}(\wb,z)=\log(\wb^{\T}z)$,
\begin{equation}\label{eq:EmFS}
E^{(m)}(g)=\exp\big\{m\,[\Phi_{FS}(\wb,g^{-1}z)-\Phi_{FS}(\wb,z)]\big\},\qquad
|E^{(m)}_{[z]}(g)|^{2}=e^{-m\,D_{FS}([z],[gz])} :
\end{equation}
the potential formula \eqref{eq:EK} holds on the orbit with $\Phi_J/\lambda$
replaced by $m\,\Phi_{FS}$.
\item \emph{Stabilizer character.} Let $K_{[z]}\cong U(1)\times U(N-1)$ be the stabilizer of
$\mu(z)$ and $\chi_z$ its character $gz=\chi_z(g)z$. Then
$E^{(m)}_{[z]}(hg)=E^{(m)}_{[z]}(gh)=\chi_z(g)^{-m}E^{(m)}_{[z]}(h)$ for $g\in K_{[z]}$,
and the differential of $\chi_z^{-m}$
is $\tfrac i\lambda\mu(z_m)|_{\kk_{[z]}}$, where $z_m$ is the point of the ray of $z$
with $|z_m|^{2}=\lambda m$.
\item \emph{Representation.}
$E^{(m)}_{[z]}(g)=\langle\zeta^{\otimes m}|\Sym^{m}(g^{-1})|\zeta^{\otimes m}\rangle$: the
highest-weight kernel of $\Sym^{m}\C^{N}$ for the Borel subgroup fixing $[z]$.
\end{enumerate}
\end{theorem}
\begin{proof}
(1) Expand $\exp(\zb^{\T}g^{-1}z/\lambda)$ in \eqref{eq:EK} and use
$E(e^{-i\theta}g)=\exp[(e^{i\theta}\zb^{\T}g^{-1}z-|z|^{2})/\lambda]$; the product
rule follows from the group law by taking Fourier coefficients in two
central angles. (2), (3) are read from \eqref{eq:Em};
$D_{FS}([z],[w])=-\log(|\zb^{\T}w|^{2}/|z|^{2}|w|^{2})$. (4)
$\zb^{\T}g^{-1}=\chi_z(g)^{-1}\zb^{\T}$ for $g\in K_{[z]}$; if $P_Az=-i\vartheta z$ then
$H_A(z)=\vartheta|z|^{2}$ and $\chi_z^{-m}(e^{tA})=e^{itm\vartheta}$. (5) The
pure tensor $\zeta^{\otimes m}$ is the highest-weight vector.
\end{proof}

The theorem relates the weight to the representation.
\begin{itemize}
\item The flat star exponential, built from $\Phi_J$ alone, \emph{contains}
the star exponentials of all the K\"ahler orbits $\CP^{N-1}$: they are its
isotypic components under the central circle, which is the fibre of the
moment map.
\item The weight is selected in two steps. The Gaussian of the cell fixes
\emph{which vector} of each level is used: in operator terms, the $m$-th component of $e_z$ is
$e^{-|z|^{2}/2\lambda}z^{\otimes m}/\sqrt{\lambda^{m}m!}$, a highest-weight
vector. The value of the Casimir fixes \emph{which level}.
\item Integrality is not imposed on the classical orbit: every radius
$r=|z|^{2}$ is allowed, as Fronsdal stressed for the sphere. The integer $m$
arises from single-valuedness on the compact circle, and for given $r$ it is
Poisson distributed with mean $r/\lambda$. Kirillov's correspondence
$r=\lambda m$ holds for the mean, and sharply as $\lambda\to0$.
\item The algebra at level $m$ is the reduction of the cell algebra: the
$U(1)_J$-invariant polynomials form a subalgebra in which $H_0$ is central,
and its quotient by $H_0=\lambda m$ is $\End(\Sym^{m}\C^{N})$ with the holomorphic
star product of $\CP^{N-1}$; compare~\cite{BBEW}.
\end{itemize}

\subsection{Trace $=$ character and exact stationary phase}
\begin{theorem}\label{thm:char}
For $g\in U(N)$ without eigenvalue $1$ (and as distributions in general),
\begin{align}\label{eq:character}
\tau\big(E(g)\big)&=\frac1{\det(1-g^{-1})}=\sum_{m\ge0}\chi_m(g),\\
\tau\big(\Pi_mE^{(m)}(g)\big)&=d_m\int_{\CP^{N-1}}E^{(m)}_{[\zeta]}(g)\,d\bar\beta([\zeta])=\chi_m(g),\notag
\end{align}
where $\bar\beta$ is the invariant probability measure of $\CP^{N-1}$ and
$\chi_m(g)$ is the trace of $a\mapsto a\circ g^{-1}$ on homogeneous
polynomials of degree $m$ (the character of $\Sym^{m}\C^{N}$ at $g^{-1}$).
\end{theorem}
\begin{proof}
$\tau(E(g))=\int e^{-\zb^{\T}(1-g^{-1})z/\lambda}d^{2N}z/(\pi\lambda)^{N}$ is a
Gaussian integral, and $1/\det(1-g^{-1})$ is the generating function of the
complete symmetric polynomials in the eigenvalues of $g^{-1}$. The second
line is its Fourier coefficient along the central circle, with the radial
integral \eqref{eq:dim}.
\end{proof}
The character is here the result of a Gaussian integration over phase
space: the only critical point is the fixed point $z=0$ of $g$, i.e.\ the
fibre of the Lagrangian \eqref{eq:LambdaG} over $g$, and stationary phase is
exact~\cite{DH}. For the translations the same integral gives
\eqref{eq:trace}: $g$ has no fixed point unless $u=0$, and the character is
supported on the centre.

\section{Fronsdal's transform and the irreducible sector}\label{sec:plancherel}

We record the Plancherel formula for Fronsdal's transform at a fixed central
character, which is used in the statistical discussion below, and the description it gives of
the irreducible sector. The harmonic analysis that grows out of it
(reproducing kernel spaces, bandlimited functions, vector coherent states
and sampling) is developed in Appendix~\ref{sec:rkhs}.

\subsection{Functions at central charge $1/\lambda$}
Let $L^{2}_\lambda(\HV)$ be the space of functions $\Phi(u,t)=e^{it/\lambda}\Phi(u,0)$ on $\HV$
with $\|\Phi\|^{2}=\int_V|\Phi(u,0)|^{2}\,dv(u)<\infty$, where
$dv=\mu_\omega/(2\pi\lambda)^{N}$. For such functions the convolution and the
adapted Fourier transform are taken on $V=\HV/Z$,
\[
(\Phi_1\ast\Phi_2)(g)=\int_V\Phi_1(h)\,\Phi_2(h^{-1}g)\,dv(h),\qquad
(\EE\Phi)(x)=\int_V\Phi(h)\,E(h^{-1})(x)\,dv(h),
\]
the integrands being independent of the central coordinate of $h$. The
relations \eqref{eq:intertw} hold as before, $\EE(\Phi_1\ast\Phi_2)=\EE\Phi_2\st\EE\Phi_1$, and
$\EE\big(T(g)\Phi\big)=E(g)\st\EE\Phi$ for the right translations
$(T(g)\Phi)(g')=\Phi(g'g)$. We write $\widehat F(u)=\int_VF\,e_u\,dv$ for the
Fourier transform on $V$, and $\mathcal A^{2}_J$ for the space of functions
$F$ on $V$ with $\tau(F^{*}\st F)<\infty$.

\begin{lemma}[Plancherel formula for Fronsdal's transform]\label{lem:phiA}
On the Fourier side $\EE$ is multiplication by the ordering function:
$\widehat{\EE\Phi}(u)=D_J(u)\,\Phi(u,0)$. It is an isometric isomorphism of
$L^{2}_\lambda(\HV)$ onto $\mathcal A^{2}_J$, with inverse
\[
F\longmapsto\phi_F,\qquad \phi_F(g):=\tau\big(F\st E(g)\big),
\]
and
\[
\EE\phi_F=F,\qquad \phi_F\ast\phi_G=\phi_{G\st F},\qquad \|\phi_F\|^{2}=\tau(F^{*}\st F),\qquad
\phi_{F^{*}}(g)=\overline{\phi_F(g^{-1})} .
\]
\end{lemma}
\begin{proof}
$E(h^{-1})=D_J(u)\,e_{-u}$ for $h=(u,0)$, and Fourier inversion for the measure
$dv$ gives the first statement. By \eqref{eq:hJ},
$\tau(e_{-v}\st e_u)=e^{g_J(u,u)/2\lambda}\delta_v(u)=D_J(u)^{-2}\delta_v(u)$, so
$\phi_F(u,0)=\widehat F(u)/D_J(u)$, which inverts it, and
$\tau(G^{*}\st F)=\int\overline{\widehat G}\,\widehat F\,D_J^{-2}\,dv$ gives the
isometry. The product rule follows from $\EE(\phi_F\ast\phi_G)=G\st F$ and
injectivity, and the last identity from $E(g)^{*}=E(g^{-1})$.
\end{proof}
In operator terms $\phi_F(g)=\Tr(\Op(F)\pi(g))$: the lemma is the Plancherel
theorem of the Heisenberg group, and $\EE\phi_F=F$ is the statement
of Cahen and Gutt \cite{CaGu} that the adapted Fourier
transform of a matrix coefficient is the symbol of the operator. Here it is
a Fourier inversion formula in the cell algebra.

\subsection{The irreducible sector}
Apply the lemma to the cell $\rho_0$. Its transform is
\[
\phi_J(g):=\phi_{\rho_0}(g)=\tau\big(\rho_0\st E(g)\big)=E(g)(0)=D_J(u)\,e^{it/\lambda},
\]
the ordering function of the cell times the central character. Since
$\rho_0$ is a self-adjoint idempotent, $\phi_J\ast\phi_J=\phi_J$ and
$\Phi\mapsto\phi_J\ast\Phi$ is an orthogonal projection of $L^{2}_\lambda(\HV)$. Its range is
described in four ways (Corollary~\ref{cor:rank1}):
\[
\underbrace{\{\Phi=\phi_J\ast\Phi\}}_{\text{reproducing kernel space}}
=\underbrace{\{(l(w)+il(Jw))\Phi=0\}}_{\text{induced representation}}
\ \xrightarrow{\ \EE\ }\
\underbrace{\{F\st\rho_0=F\}}_{\text{$\st$-polarization}}
=\underbrace{\mathcal O_J\,\Omega_{J,\lambda}}_{\text{Fock module}} ,
\]
and it is also the GNS space of the state $\rho_0$
(Proposition~\ref{prop:gns}). So one element of the cell algebra, the cell, is
at once the idempotent whose ideal is the polarization, the state whose GNS
space is the representation, and, through its characteristic function $D_J$,
the kernel that reproduces: \emph{the ordering function of the cell is the
reproducing kernel of the irreducible sector}. This is the sense in which the
irreducible sector is the space of one state.

\section{A primer on the probabilistic vocabulary}\label{sec:primer}

The preceding sections constructed the star exponential, its Fourier
levels and its irreducible sector. We now make their statistical content
explicit: characteristic functions become laws, Bochner--Godement
coefficients become probabilities on the levels, and the ordering function
becomes a prior. On $V$ we use the normalization
$\widehat m(u)=\int e^{\frac i\lambda\omega(u,x)}\,dm(x)$.

The following sections use the language of probability and statistics. This section
explains it for a reader trained in harmonic analysis, in terms that reader
already uses. Nothing here is new; the point is that each probabilistic
notion is a familiar analytic one under another name.

\subsection{Laws, expectations and characteristic functions}
\begin{description}
\item[Law.] A \emph{law} (probability distribution) on a space $M$ is a
positive Borel measure $m$ with $m(M)=1$. A \emph{random variable} with law
$m$ is a device for writing integrals: if $X$ has law $m$, then
$\PP[f(X)]=\int f\,dm$ is its \emph{expectation}. Saying that $X$ is
``random'' adds nothing to the analysis; it only records that $m$ is
positive and normalized.
\item[Characteristic function.] The characteristic function of a law $m$ on
$\R^{d}$ is its Fourier transform, $\widehat m(\xi)=\int e^{i\xi\cdot x}dm(x)$. By
Bochner's theorem the characteristic functions are exactly the continuous
positive-definite functions with $\widehat m(0)=1$. On a group, or for a
Gelfand pair, positive-definite functions are the analogous objects, and the
Bochner--Godement theorem \cite{God,Far} writes a normalized one as an integral of
positive-definite spherical functions against a probability measure on the
spectrum: \emph{that measure is a law}, and it is the main probabilistic
object of \S\ref{sec:bochner}.
\item[Moments and cumulants.] The Taylor coefficients of $\widehat m$ at $0$
are the moments of $m$; those of $\log\widehat m$ are the \emph{cumulants}.
The first cumulant is the mean, the second the variance (or covariance
matrix), and a law all of whose cumulants beyond the second vanish is a
Gaussian. In Theorem~\ref{thm:cumulant} the first cumulant of the star
exponential is the moment map and the second is half the K\"ahler metric.
\item[Independence and convolution.] If $X$ and $Y$ are independent with
laws $m_1,m_2$, the law of $X+Y$ is the convolution $m_1\ast m_2$, and its
characteristic function is the product $\widehat m_1\widehat m_2$. The law of
large numbers and the central limit theorem are statements about the
convolution powers $m^{\ast k}$ suitably rescaled: they concentrate at the
mean, and their fluctuations at scale $\sqrt k$ become Gaussian.
\item[Noise.] Observing a quantity through an instrument with random error
of law $\nu$ replaces its law $m$ by $m\ast\nu$, i.e.\ multiplies the
characteristic function by $\widehat\nu$. A Fourier multiplier $D$ that is a
characteristic function is therefore ``additive noise''
(Proposition~\ref{prop:noise}), and dividing by it is a \emph{deconvolution},
which is in general not positive.
\end{description}

\subsection{The laws that occur}
\begin{description}
\item[Gaussian.] On $V$ with covariance $\Sigma$, density proportional to
$e^{-\frac12\Sigma^{-1}(x,x)}$ and characteristic function
$e^{-\frac12\Sigma(\xi,\xi)}$. The cell density $\rho_{J,\lambda}$ of \cite{CC} is the
Gaussian of covariance $\lambda\Sigma_J$.
\item[Poisson.] On $\N$ with mean $a>0$: $p(m)=e^{-a}a^{m}/m!$, characteristic
function $\theta\mapsto\exp[a(e^{i\theta}-1)]$. It is the law of the number of
events when they occur independently at constant rate. The projectors
$\Pi_m$ of \eqref{eq:spectral} are Poisson probabilities with mean
$|z|^{2}/\lambda$.
\item[Compound and mixed Poisson.] A \emph{compound} Poisson law is the law
of $\sum_kc_kM_k$ with $M_k$ independent Poisson variables; a \emph{mixed}
Poisson law is a Poisson law whose mean is itself random, i.e.\ the average
$\int\Pi_m(r/\lambda)\,dp(r)$ over a law $p$ of the mean.
\item[Gamma and negative binomial.] The Gamma law on $(0,\infty)$ has density
proportional to $r^{k-1}e^{-r/\theta}$. A Poisson law whose mean is Gamma
distributed is a \emph{negative binomial} law,
$\nu(m)=\binom{m+N-1}{m}q^{m}(1-q)^{N}$. In
Example~\ref{ex:ensembles} it is the law of the level in the heat kernel.

\item[Ensembles.] Statistical mechanics uses three standard laws on phase
space. The \emph{microcanonical} ensemble is the uniform law on an energy
shell $H=E$; the \emph{canonical} (Gibbs) ensemble at inverse temperature
$\beta$ has density proportional to $e^{-\beta H}$; and the improper Liouville
measure is the limit of no information. In \S\ref{sec:bochner} they are
laws on $V$, and their images on the spectrum of $U(N)$ are a Poisson, a
negative binomial and the Plancherel weights $d_m$.
\end{description}

\subsection{Priors, posteriors and maximum entropy}
\begin{description}
\item[Prior and posterior.] In Bayesian statistics a \emph{prior} is a law
expressing what is assumed about an unknown quantity before the data are
seen. Given data, Bayes' formula multiplies the prior by the
\emph{likelihood}, the probability of the data as a function of the unknown,
and renormalizes; the result is the \emph{posterior} law.
\item[Non-informative priors.] When the unknown is acted on by a group and
nothing distinguishes one point of an orbit from another, Jaynes' principle
\cite{Jay} takes as prior the invariant measure: Haar measure for a compact
group, Lebesgue measure for translations. This is the sense in which the
symmetric (Moyal) ordering, a Haar average over permutations, expresses
total ignorance of the order of factors.
\item[Maximum entropy.] The Fourier decomposition \[ E(e^{tA_0}) = \sum_m e^{it\varepsilon_m/\lambda}\Pi_m \] determines the available levels, their star-idempotents, and their multiplicities $d_m=\tau(\Pi_m)$. An invariant statistical law is therefore a choice \[ \varrho=\sum_m\frac{p_m}{d_m}\Pi_m, \qquad p_m\geq0, \qquad \sum_m p_m=1. \] Maximum entropy is an additional selection principle on this Fourier-determined simplex. At prescribed mean $\sum_m p_m\varepsilon_m=E$, maximizing \[ S(p)=-\sum_m p_m\log\frac{p_m}{d_m} \] gives \[ p_m=Z(\beta)^{-1}d_m e^{-\beta\varepsilon_m}. \] Thus the star exponential determines the available alternatives, their multiplicities, and the simplex of probability laws. After the mean energy has additionally been prescribed, maximum entropy selects the Gibbs member of this simplex.
\end{description}

\begin{remark}[Ordering functions as priors]\label{rem:ordering-prior} Fronsdal's equations determine the star exponential up to an ordering function $D$ on the translations and a character on the compact rotations. Positive definiteness determines whether these functions are Fourier transforms of positive measures and hence admit a statistical interpretation. The ordering freedom may then be read as a choice of prior: symmetry restricts the admissible measures, the positive cell polarization selects the Gaussian $D_J$, and, on the Fourier spectrum of the compact flow, maximum entropy selects a Gibbs weighting once a mean energy has been prescribed. In harmonic-analytic terms, the problem is to classify the normalized positive-definite ordering functions compatible with the invariant star product and to identify their Bochner measures. \end{remark}

\begin{remark}[Square-root amplitudes and Koopman transport] \label{rem:accardi} The statistical interpretation used here is the Koopman--Accardi one \cite{Acc}. A probability law $\mu$ on $M$ is represented by its unit half-density $\sqrt{\mu}$, with \[ \langle\sqrt{\mu},\sqrt{\nu}\rangle = \int_M\sqrt{d\mu\,d\nu}. \] A vector $f\sqrt{\mu}$ is an amplitude of the law $|f|^2\mu$; its phase contains transport information not present in the law itself. Multiplication by a function $a$ and Koopman pullback then give, respectively, the commutative statistical algebra and its transport: \begin{equation}\label{eq:charfun} \big\langle e^{\,itM_a}\sqrt{\mu},\sqrt{\mu}\big\rangle = \int_M e^{ita}\,d\mu. \end{equation} For a covariance cell, $\sqrt{\rho_{J,\lambda}}$ is the reference amplitude, and the isometric embedding \[ a\,\Omega_{J,\lambda} \longmapsto a\sqrt{\rho_{J,\lambda}} \] identifies the Fock module with its holomorphically polarized subspace. Thus the Hilbert-space language used below arises from classical laws and their transport, rather than from a postulated quantum state space. \end{remark}

\section{Characteristic functions and Bochner--Godement on the cell} \label{sec:bochner} The star exponential has two complementary statistical readings. Along translations it is the characteristic function of a Gaussian law on phase space. Along a compact one-parameter subgroup, its Fourier development determines the available discrete values and their probabilities. Averaging the base point over a law on $V$ then transports that law to the spherical spectrum. The Bochner--Godement theorem identifies the resulting spectral coefficients as a probability law. 

\subsection{The laws carried by the star exponential} \label{sec:poisson} \begin{theorem}\label{thm:cumulant} On the real form, let $u\in V$ and $A\in\kk$, and put $C_A=iP_A$, which is Hermitian. Then \begin{equation}\label{eq:cumulants} \log E(tu)(x) = \frac{it}{\lambda}h_u(x) -\frac{t^2}{4\lambda}g_J(u,u), \qquad \log E(e^{tA})(z) = \sum_{n\ge1} \frac{(it)^n}{n!}\, \frac{\zb^TC_A^nz}{\lambda}. \end{equation} Consequently: \begin{enumerate} \item The function $t\mapsto E(tu)(x)$ is the characteristic function of a Gaussian variable with mean $h_u(x)/\lambda$ and variance $g_J(u,u)/(2\lambda)$. Equivalently, $u\mapsto E(u)(x)$ is the characteristic function of $\rho_{J,\lambda/2}(\,\cdot-x)$. \item If $c_k$ are the eigenvalues of $C_A$ and $z_k$ the components of $z$ in an eigenbasis, then $t\mapsto E(e^{tA})(z)$ is the characteristic function of \[ \sum_k c_kM_k, \qquad M_k\sim\operatorname{Poisson} \left(\frac{|z_k|^2}{\lambda}\right), \] with the $M_k$ independent. On a maximal torus with weights $\alpha_k$, the corresponding lattice-valued variable is $M=\sum_kM_k\alpha_k$. \item In both cases the first two cumulants of the value generated by $X$ are \begin{equation}\label{eq:meanvar} \operatorname{mean} = \frac{h_X(x)}{\lambda} = \frac{\langle\mu(x),X\rangle}{\lambda}, \qquad \operatorname{variance} = \frac{g_J(X_V,X_V)}{2\lambda}, \end{equation} where $X_V=u$ for a translation and $X_V=Ax$ for a rotation. \end{enumerate} \end{theorem} \begin{proof} The translation statement is \eqref{eq:Etranslreal}. For rotations, \eqref{eq:EK} gives \[ E(e^{tA})(z) = \exp\left[ \sum_k\frac{|z_k|^2}{\lambda} \bigl(e^{itc_k}-1\bigr) \right], \] the product of the characteristic functions of the independent Poisson variables. Differentiating \eqref{eq:cumulants} at $t=0$ and using \[ \zb^TC_Az=H_A, \qquad \zb^TC_A^2z = \frac12g_J(Ax,Ax) \] gives \eqref{eq:meanvar}. \end{proof} Thus the moment map is the first cumulant and the covariance metric is the second. For translations the higher cumulants vanish, whereas the compact flow has a discrete Fourier spectrum. In particular, \eqref{eq:spectral} gives \begin{equation}\label{eq:level-law} E(e^{-i\theta})(z) = \sum_{m\ge0}e^{im\theta}\Pi_m(z), \qquad \Pi_m(z) = e^{-H_0(z)/\lambda} \frac{(H_0(z)/\lambda)^m}{m!}. \end{equation} The star exponential therefore determines the available levels $m$, their idempotents $\Pi_m$, and, at each $z$, the Poisson law $m\mapsto\Pi_m(z)$. The probabilities are Fourier coefficients of the compact flow, not an additional postulate.
\subsection{From phase-space laws to spectral laws} For $K=U(N)$, only the representations $\Sym^m\C^N$ occur in the cell. Write \[ d_m=\tau(\Pi_m)=\binom{m+N-1}{N-1}, \qquad \varphi_m=\frac{\chi_m}{d_m}. \] The functions $\varphi_m$ are the normalized positive-definite spherical functions carried by the levels. By the Bochner--Godement theorem, every normalized continuous positive-definite class function supported on this spectrum has a unique expansion \[ \psi=\sum_{m\ge0}\nu(m)\varphi_m, \qquad \nu(m)\ge0, \qquad \sum_m\nu(m)=1. \] Thus the Fourier development of the star exponential supplies the available elementary alternatives $\varphi_m$, while Bochner--Godement identifies their admissible mixtures with probability laws $\nu$ on the levels. \begin{theorem}[Bochner--Godement transport]\label{thm:BG} Let $p$ be a probability measure on $V$ and define \[ \psi_p(g) = \int_V\int_K E(kgk^{-1})(x)\,dk\,dp(x). \] Then $\psi_p$ is a normalized continuous positive-definite class function on $U(N)$, and \begin{equation}\label{eq:BG} \psi_p(g) = \sum_{m\ge0}\nu_p(m)\varphi_m(g), \qquad \nu_p(m) = \int_V\Pi_m(z)\,dp(z). \end{equation} Hence $\nu_p$ is the mixed Poisson law obtained by first choosing $z$ with law $p$ and then choosing the level with conditional law $m\mapsto\Pi_m(z)$. If $p$ is $K$-invariant, the $K$-average is redundant and \[ \psi_p(g)=\int_VE(g)(x)\,dp(x). \] \end{theorem} \begin{proof} For each $x$, the function $g\mapsto E(g)(x)$ is of positive type: if $B=\sum_i c_iE(g_i)$, then \[ \sum_{i,j}c_i\bar c_jE(g_j^{-1}g_i)(x) = (B^*\st B)(x)\ge0 \] by \eqref{eq:positivity}. Positivity and normalization are preserved by averaging over $K$ and $p$. From Theorem~\ref{thm:poisson}, \[ E(g)(z)=\sum_{m\ge0}\Pi_m(z)E^{(m)}_{[z]}(g), \] and averaging the highest-weight kernel over $K$ gives \[ \int_KE^{(m)}_{[k^{-1}z]}(g)\,dk = \frac{\chi_m(g)}{d_m} = \varphi_m(g). \] Substitution yields \eqref{eq:BG}. Finally, $\sum_m\nu_p(m)=1$ follows from $\sum_m\Pi_m=1$. \end{proof} The theorem separates two roles. The star exponential fixes the spectral alternatives and the conditional probabilities $\Pi_m(z)$. The phase-space law $p$ supplies the remaining statistical information and induces the level law $\nu_p$. No maximum-entropy principle is involved at this stage; maximum entropy enters only later, when one selects a particular $\nu$ after prescribing its mean energy. 

\subsection{Three invariant phase-space laws} \begin{example}[Microcanonical, canonical and Liouville laws] \label{ex:ensembles} \begin{enumerate} \item \emph{Microcanonical.} If $p=\sigma_r$ is the invariant probability measure on $H_0=r$, then \[ \nu_{\sigma_r}(m) = e^{-r/\lambda} \frac{(r/\lambda)^m}{m!}. \] Fixing the classical value $r$ therefore produces a Poisson law on the Fourier levels, with mean $r/\lambda$. \item \emph{Canonical.} If \[ dp_\beta(z) = Z_\beta^{-1}e^{-\beta H_0(z)}\,d\mu_\omega(z), \] then $H_0/\lambda$ has a Gamma law and its Poisson mixture is negative binomial: \[ \nu_\beta(m) = d_m(1-q)^Nq^m, \qquad q=(1+\beta\lambda)^{-1}. \] This is the Gibbs weighting of the levels, including their multiplicities $d_m$. \item \emph{Liouville.} For the unnormalized Liouville measure, \[ \nu(m)=d_m. \] The resulting spherical transform is the character $\sum_m\chi_m$, in agreement with Theorem~\ref{thm:char}. \end{enumerate} \end{example} The first law fixes the Casimir and lets the cell spread it over the available Fourier levels. The second also randomizes the Casimir, turning the Poisson law into a negative binomial law. The third is not a probability law: it records the Plancherel multiplicities and recovers the trace. \begin{remark}[Probability of a level]\label{rem:levelprob} For a cell centred at $z$, \begin{equation}\label{eq:levelprob} \Pi_m(z) = \tau(\rho_z\st\Pi_m). \end{equation} This identity does not require a measurement interpretation. It says that the $m$-th Fourier coefficient of the compact star exponential, evaluated in the cell at $z$, is the conditional probability of that level. Averaging \eqref{eq:levelprob} against a phase-space law $p$ gives precisely the Bochner--Godement law $\nu_p(m)$ in \eqref{eq:BG}. \end{remark}

\section{Ordering as a choice of prior}\label{sec:prior}

This section proves the thesis stated in the introduction. The freedom left
by Fronsdal's construction is treated in the order in which it appears: the
order of non-commuting factors; the ordering function $D$ of the translations
(Theorem~\ref{thm:lift}); a character of the rotations
(Theorem~\ref{thm:fronsdal}(2)); and the law of the level on the central
circle. The usual ways of fixing it (the symmetric choice $D=1$, the
Gaussian of the cell) are averages
with respect to natural measures, which is what Jaynes' principle
(\S\ref{sec:primer}) prescribes. Section~\ref{sec:yoshioka} then treats the
whole family of Gaussian orderings at once.

\subsection{Symmetrization is a Haar average}
The Weyl correspondence sends a product of linear functions to
\[
\mathrm{sym}(h_1\cdots h_n)=\frac1{n!}\sum_{s\in S_n}\hat h_{s(1)}\cdots\hat h_{s(n)}
=\PP_{s\sim\mathrm{Haar}(S_n)}\big[\hat h_{s(1)}\cdots\hat h_{s(n)}\big],
\]
the expectation over a uniformly random ordering, and gives the plane wave
$\Exp_M(X)=e^{\frac i\lambda h_X}$ exactly. It is the only ordering rule
invariant under relabelling of the factors; a non-uniform rule, such as
normal ordering, needs extra data, namely a polarization, which breaks the
symmetry down to its stabilizer.

\subsection{Ordering functions are noise}
\begin{remark}[Two positivity tests for an ordering function] \label{rem:twopos} An ordering function $D:V\to\C$, $D(0)=1$, may be tested against two group laws. It is \emph{noise-positive} when it is positive definite on the additive group $V$; by Bochner's theorem this is equivalent to \[ D=\widehat{\nu_D} \] for a probability measure $\nu_D$ on phase space. It is \emph{transport-positive at scale $\lambda$} when \[ (u,t)\longmapsto e^{it/\lambda}D(u) \] is positive definite on $H(V)$, equivalently when \[ \left[ D(u_j-u_k) e^{\frac{i}{2\lambda}\omega(u_j,u_k)} \right]_{j,k}\geq0. \] The two conditions are independent in general. The cell Gaussian $D_J$ obeys both and connects them: \[ \widehat m\ \text{noise-positive} \quad\Longrightarrow\quad D_J\widehat m\ \text{transport-positive}, \] while \[ D\ \text{transport-positive} \quad\Longrightarrow\quad D_JD\ \text{noise-positive}. \] For a Gaussian ordering, transport positivity is the covariance bound of Theorem~\ref{thm:three}(iii), and equality characterizes the cells. Both implications follow from the Schur product theorem. For $B=\sum_jc_jE(u_j,0)$, inequality \eqref{eq:positivity} at $x=0$ gives \[ \left[ D_J(u_j-u_k)\, e^{\frac{i}{2\lambda}\omega(u_j,u_k)} \right]_{j,k}\geq0, \] so $D_J$ is transport-positive, and the complex conjugate matrix, with the opposite phase, is positive as well. The entrywise product of the first matrix with $[\widehat m(u_j-u_k)]\geq0$ gives the first implication; the entrywise product of the conjugate matrix with $[D(u_j-u_k)e^{\frac{i}{2\lambda}\omega(u_j,u_k)}]\geq0$ cancels the phases and gives the second. \end{remark}

\begin{definition}\label{def:prior}
A \emph{prior for the translations} is the normalized functional $\nu_D$
on $V$ whose Fourier transform is $D$. It is called noise-positive or
transport-positive when $D$ is, in the sense of Remark~\ref{rem:twopos};
\emph{signed} when $\nu_D$ is a finite signed measure; and
\emph{distributional} otherwise.
\end{definition}
\begin{proposition}[Ordering function and noise]\label{prop:noise}
If $D$ is continuous and noise-positive, there is a unique probability
measure $\nu_D$ with $D=\widehat{\nu_D}$, and
\begin{equation}\label{eq:noise}
\Exp_D(X)(x)=\PP_{\eta\sim\nu_D}\big[\Exp_M(X)(x+\eta)\big],\qquad T_Df=\nu_D^{\vee}\ast f .
\end{equation}
$D(0)=1$ is unit mass and $dD_0=0$ is zero mean: the instrument is unbiased.
\end{proposition}
Thus a positive-definite reordering is the symmetric one observed through
additive noise on phase space: the confidence function of Prugove\v{c}ki's
stochastic phase space~\cite{Pru}, and the statistical observables of
\cite{AT2,CC}. Symmetrization is total ignorance about the ordering and, by
\eqref{eq:noise} with $D=1$, total sharpness on the phase-space side
($\nu_D=\delta_0$): ignorance in one variable is sharpness in the
Fourier-dual one. If $D$ is a characteristic function, $D^{-1}$ is a
deconvolution and in general not positive in either sense.

\subsection{Translations: invariance decides how much freedom remains}
$Sp(V,\omega)$ acts on $\HV$ by $S\cdot(u,t)=(Su,t)$ and on functions by
$S_*f=f\circ S^{-1}$; $S_*$ is an automorphism of $\st_M$, and $\st_D$ is
covariant under $S$ iff $D\circ S=D$.

\begin{proposition}\label{prop:heis}
\begin{enumerate}
\item Any $D$ with $D(0)=1$ gives an $\HV$-invariant star product:
invariance under translations alone leaves an arbitrary prior.
\item Covariance under a group $\mathcal K\subset Sp(V,\omega)$ forces $D$ to
be $\mathcal K$-invariant. For $\mathcal K=Sp(V,\omega)$ this gives
$D\equiv1$: the Moyal product is the unique fully covariant
ordering~\cite[\S10]{Fr}; its prior $\delta_0$ is noise-positive and not
transport-positive. For $\mathcal K=U(N)$, $D$ is radial in the $J$-metric.
\item The Gaussian $D_J$ is the prior $\rho_{J,\lambda/2}$ of the cell:
\begin{equation}\label{eq:Wicknoise}
E(u,t)(x)=\PP_{\eta\sim\rho_{J,\lambda/2}}\big[E_M(u,t)(x+\eta)\big],\qquad T(f\st_Mg)=Tf\st Tg .
\end{equation}
It is noise-positive and transport-positive, being the characteristic
function of the cell, $D_J(u)=\tau(\rho_0\st E(u))$, and it is
extremal: no Gaussian prior with smaller covariance is transport-positive.
\item The inverse Gaussian $D_J^{-1}$ (contravariant ordering) is unbounded:
a distributional prior, i.e.\ deconvolution~\cite{CG}.
\end{enumerate}
\end{proposition}
\begin{proof}
(1) Proposition~\ref{prop:starD}. (2) $Sp(V,\omega)$ is transitive on
$V\setminus\{0\}$, so a continuous invariant $D$ is constant, equal to
$D(0)=1$. (3) \eqref{eq:planewaves}, \cite[Theorem~5.2]{CC} and
Theorem~\ref{thm:three}(iii). (4) is clear.
\end{proof}
Enlarging the algebra of distinguished observables (Fronsdal's remark that
``the degree of arbitrariness \dots\ is evidently less, the larger the
quantization algebra''~\cite[\S10]{Fr}) is enlarging the group under which
the prior must be invariant. With the full symplectic symmetry only the
trivial prior survives; with a complex structure the Gaussian of the cell is
admitted. Squeezing the cell \eqref{eq:PsiSqueezedCell} changes neither the orbit
nor the character, only the prior. The ordering equivalence between two cells is
never a smoothing \cite[Remark~5.3]{CC}, and the Moyal algebra is their
common sharp refinement.

\begin{example}[One degree of freedom: three orderings, three quasi-probabilities]\label{ex:orderings}
For $N=1$ the three orderings of Proposition~\ref{prop:order} are the
classical ones of Cahill and Glauber \cite{CG}. The symbol of the translation
$W(u)=\Op(E(u))$ in each of them, and the quasi-probability of a state $\rho$
against which those symbols must be integrated to give expectation values,
are:
\begin{center}
\renewcommand{\arraystretch}{1.2}
\small
\begin{tabular}{@{}lllll@{}}
\toprule
$k$ & ordering & $D(u)$ & prior $\nu_D$ & paired with\\
\midrule
$0$ & normal (cell, Wick) & $e^{-|u|^{2}/2\lambda}$ & $\rho_{J,\lambda/2}$ & $P_\rho$ (Glauber--Sudarshan)\\
$1$ & symmetric (Moyal, Weyl) & $1$ & $\delta_0$ & $W_\rho$ (Wigner)\\
$2$ & antinormal (contravariant) & $e^{+|u|^{2}/2\lambda}$ & deconvolution & $Q_\rho$ (Husimi)\\
\bottomrule
\end{tabular}
\end{center}
The general rule is $\Tr(\rho A)=\int A_s\,F_{\rho,-s}$ (operator notation; $\rho$ is a density matrix with cell symbol $\varrho$, and
$Q_\rho=\varrho$, $W_\rho=T^{-1}\varrho$, $P_\rho=T^{-2}\varrho$): the $s$-ordered symbol is
paired with the $(-s)$-quasi-probability. Smoothing on one side is
sharpening on the other. The Husimi function is a probability density, but it pairs with the contravariant symbols,
whose prior is not a measure; the cell symbols have a positive prior, but
they pair with the Glauber--Sudarshan function, which is in general a
distribution. The Moyal ordering sits in the middle, with the sharp prior
and the Wigner function, which is a signed density. Which ordering is
``right'' is thus not a question about the algebra, which is the same in all
three cases, but about where one wishes the positivity to lie.
\end{example}

\begin{remark}[Real polarizations]
For a Lagrangian splitting $V=L\oplus L'$, $u=a+b$, the ordering function
$D(u)=e^{\mp\frac i{2\lambda}\omega(a,b)}$ gives the standard orderings. It has
modulus one and is positive in neither sense: a complex Gaussian prior, a
degenerate boundary case of the cells.
\end{remark}

\subsection{Rotations: orderings shift the zero-point energy}\label{sec:order}
For $A\in\kk$, $T^{k}H_A=H_A+\tfrac{k\lambda}2\tr C_A$, so by
Theorem~\ref{thm:fronsdal}(2)
\begin{equation}\label{eq:detshift}
\exp_\st\!\Big(\frac{it}\lambda\,T^{k}H_A\Big)=\det(g)^{-k/2}\,E(g),\qquad g=e^{tA}.
\end{equation}
\begin{proposition}\label{prop:order}
The function $H_A$, exponentiated in the ordering whose symbols are $T^{-k}$
of the cell symbols, has the star exponential \eqref{eq:detshift}: $k=0$ is
the cell ordering, $k=1$ the Moyal ordering, and $k=2$ the contravariant
ordering. The spectrum of $H_0$ is $\lambda(m+\tfrac{kN}2)$ and the trace is
$\det(g)^{-k/2}/\det(1-g^{-1})$; for $k=1$ this is $1/\det(g^{1/2}-g^{-1/2})$.
\end{proposition}
The ordering and the zero-point energy
are one datum:
\[
\text{ordering }T^{-k}
\ \longleftrightarrow\ \mu|_\kk(0)=\tfrac{k\lambda}2\tr
\ \longleftrightarrow\ \text{character }\det{}^{-k/2}.
\]
The sharp prior of the Moyal ordering corresponds on the compact side to the
shifted weights $m+\tfrac N2$, and the Gaussian prior of the cell to the
unshifted highest weights $m$. The square root in the Moyal case is the
metaplectic phenomenon of \S\ref{sec:poslag}: full $Sp(V,\omega)$-covariance
(Proposition~\ref{prop:heis}(2)) can only be implemented on the double cover,
whose restriction to $U(N)$ carries the factor $\det^{-1/2}$. The cell
ordering gives up full symplectic covariance, keeps $U(N)$, and in exchange
its zero-point energy is zero.

\subsection{The central circle: the special Hermite semigroup, thermal laws and Planck's law} \label{sec:thermalsub} The central-circle decomposition \[ E(e^{-i\theta}) = \sum_{m\geq0}e^{im\theta}\Pi_m \] determines the available levels \(m\), their multiplicities \(d_m=\tau(\Pi_m)\), and the simplex of laws on those levels. The heat semigroup of the Heisenberg sub-Laplacian selects a one-parameter curve in this simplex. We use here the standard relation between the Heisenberg heat kernel, the special Hermite semigroup and the Hermite semigroup under the central Fourier and Weyl transforms; see \cite[\S\S2.6--2.7]{ThangaveluSemigroups}. In our normalization the special Hermite eigenvalues are \(2m+N\). The corresponding heat kernel on the translation variables contains \(\coth\beta\), whereas its Moyal symbol contains the Fourier-dual factor \(\tanh\beta\). \begin{theorem}[Heisenberg heat flow and the central Hamiltonian] \label{thm:ncchar} Let \((e_i)_{i=1}^{2N}\) be a real \(g_J\)-orthonormal basis of \(V\), and let \[ \mathcal L_J = -\sum_{i=1}^{2N}r(e_i)^2 \] be the positive Heisenberg sub-Laplacian. Let \(\nu_t\) denote the convolution semigroup generated by \(-\mathcal L_J\), and put \[ \beta=\frac{t}{\lambda}, \qquad g_J(x,x)=2H_0(x). \] Then its central Fourier transform is the special Hermite semigroup, with spectral expansion \begin{equation}\label{eq:heatlevels} \mathcal E_{D_J}\nu_t = \sum_{m\geq0} e^{-\beta(2m+N)}\Pi_m = \sum_{m\geq0} e^{-2\beta(m+N/2)}\Pi_m. \end{equation} Its Moyal symbol is \begin{equation}\label{eq:Mehler} \mathcal E_M\nu_t = \exp_{\star_M} \left( -\frac{2t}{\lambda^2}H_0 \right) = \frac{1}{\cosh^N\beta} \exp\left[ -\frac{\tanh\beta}{\lambda}g_J(x,x) \right]. \end{equation} Finally, \begin{equation}\label{eq:heatpartition} \tau(\mathcal E\nu_t) = \sum_{m\geq0}d_m e^{-\beta(2m+N)} = (2\sinh\beta)^{-N}. \end{equation} \end{theorem} \begin{proof} After Fourier transform in the centre, the positive sub-Laplacian \(\mathcal L_J\) becomes the scaled special Hermite operator. Its eigenspace of level \(m\) has eigenvalue \(2m+N\), and its spectral projector is represented in the cell algebra by \(\Pi_m\); this gives \eqref{eq:heatlevels}. Equivalently, on the representation side the Weyl transform sends the special Hermite heat kernel to the Hermite semigroup \[ e^{-\beta(2H_0/\lambda+N)}. \] The Weyl symbol of this semigroup is the Mehler Gaussian \eqref{eq:Mehler}. Taking the trace and using \[ d_m=\tau(\Pi_m) = \binom{m+N-1}{N-1}, \qquad \sum_{m\geq0}d_mq^m=(1-q)^{-N}, \] with \(q=e^{-2\beta}\), gives \eqref{eq:heatpartition}. \end{proof}

Thus Brownian time on \(\HV\) becomes inverse temperature for the central Hamiltonian: \[ t=\lambda\beta. \] On the Moyal side, the normalized transform is a centred Gaussian whose covariance is \[ \coth\beta\,\frac{\lambda}{2}\Sigma_J. \] On the cell side, the same object is a mixture of the Fourier idempotents \(\Pi_m\). The translation law and the law on the central levels are therefore two Fourier descriptions of one heat kernel. \begin{theorem}[Thermal law on the Fourier levels] \label{thm:thermal} A \(U(N)\)-invariant normalized positive functional is determined by a probability law \((p_m)_{m\geq0}\) on the Fourier levels: \begin{equation}\label{eq:invariantlaw} \varrho = \sum_{m\geq0}\frac{p_m}{d_m}\Pi_m, \qquad p_m\geq0, \qquad \sum_{m\geq0}p_m=1. \end{equation} Its translation characteristic function is \begin{equation}\label{eq:invariantD} D_\varrho(u) = \sum_{m\geq0}p_mD^{(m)}(u), \qquad D^{(m)}(u) = \frac{\tau(\Pi_m\st E(u))}{d_m}. \end{equation} For \(N=1\), \[ D^{(m)}(u) = e^{-s/2}L_m(s), \qquad s=\frac{g_J(u,u)}{2\lambda}. \] After the mean level \begin{equation}\label{eq:meanlevel} \sum_{m\geq0}m\,p_m=\bar n \end{equation} has been prescribed, the entropy \begin{equation}\label{eq:levelentropy} S(p) = -\sum_{m\geq0} p_m\log\frac{p_m}{d_m} \end{equation} is uniquely maximized by \begin{equation}\label{eq:thermalD} p_m = Z(\beta)^{-1}d_m e^{-2\beta m}, \qquad D_{J,\beta} = D_J^{\,\coth\beta}, \end{equation} where \begin{equation}\label{eq:Planck} \bar n = \frac{N}{e^{2\beta}-1}. \end{equation} Equivalently, the mean occupation per symplectic plane is \[ \frac{\bar n}{N} = \frac{1}{e^{2\beta}-1}. \] \end{theorem} \begin{proof} The central-circle decomposition \[ \mathcal F_{J,\lambda} = \bigoplus_{m\geq0}\Sym^m\C^N \] is multiplicity free under \(U(N)\). Hence a \(U(N)\)-invariant positive functional is constant on each level and has the form \eqref{eq:invariantlaw}. Pairing with \(E(u)\) gives \eqref{eq:invariantD}. To maximize \eqref{eq:levelentropy} subject to normalization and \eqref{eq:meanlevel}, introduce Lagrange multipliers. Stationarity gives \[ p_m\propto d_m e^{-2\beta m}. \] Since \[ d_m=\binom{m+N-1}{N-1}, \qquad \sum_{m\geq0}d_mq^m=(1-q)^{-N}, \] with \(q=e^{-2\beta}\), one obtains \begin{equation}\label{eq:negBinomial} p_m = d_m(1-e^{-2\beta})^N e^{-2\beta m}. \end{equation} Its mean is \eqref{eq:Planck}. The associated translation characteristic function is the Gaussian \(D_J^{\,\coth\beta}\), as follows from Theorem~\ref{thm:ncchar}. \end{proof} The logical roles are distinct. The Fourier expansion of the star exponential determines the available alternatives \[ (\Pi_m,d_m)_{m\geq0} \] and hence the admissible probability simplex. Heat flow produces the thermal curve in this simplex. Maximum entropy is an additional selection principle: after the mean energy \[ \overline E = \lambda\sum_{m\geq0}m\,p_m \] has been supplied, it selects the same Gibbs law \eqref{eq:negBinomial}. The limiting cases are: \begin{equation}\label{eq:thermalLimits} \begin{aligned} \beta\to\infty: &\qquad p_m\to\delta_{m0}, \qquad D_{J,\beta}\to D_J,\\ \beta\to0: &\qquad D_{J,\beta}(u)\to0 \quad (u\neq0). \end{aligned} \end{equation} Thus zero temperature selects the elementary cell. At infinite temperature the level law spreads without a normalized limit; after multiplication by the partition function \((2\sinh\beta)^{-N}\), the kernel converges distributionally to the character \(\chi_\lambda\). Forgetting the level leaves only the spherical character. \begin{remark}[Souriau temperature] This is the flat central-circle instance of Souriau's group thermodynamics~\cite{Sou70}. The inverse temperature is the Lie algebra element \(\beta A_0\), and the Gibbs factor is the exponential of its pairing with the moment map. In Theorem~\ref{thm:three}, a general positive Gaussian ordering has one inverse temperature \(\beta_j\) on each symplectic plane, \[ B=\sum_j\coth(\beta_j)A_0'^{(j)}. \] \end{remark}

\section{Gaussian orderings: the Cartan decomposition}\label{sec:yoshioka}

The translations and compact rotations have so far been treated
separately. For Gaussian orderings they are governed by one parameter
$B\in\mathfrak{sp}(V,\omega)^{\C}$. Its Cartan components encode the
zero-point energy, the polarization and the covariance of the prior.
The Gaussian orderings $\st_B$ were introduced in
\S\ref{sec:gaussfam}, together with Lemma~\ref{lem:gauss} and the Fourier
duality between Yoshioka's parameter and Fronsdal's ordering function; the
Cartan decomposition is that of \cite[\S4.2, \S6]{CC}.

\subsection{The ordering parameter: zero-point shift, polarization and covariance} \label{sec:three} Fix a cell $J$ and the Cartan decomposition \[ \mathfrak{sp}(V,\omega) = \mathfrak k_J\oplus\mathfrak p_J, \] where $\mathfrak k_J$ commutes with $J$ and preserves the cell, while $\mathfrak p_J$ anticommutes with $J$ and gives its infinitesimal squeezes. Write \[ B=B_{\mathfrak k}+B_{\mathfrak p}, \qquad H_B(u)=\frac12\omega(Bu,u), \] and let \[ C^+ = \{B\in\mathfrak{sp}(V,\omega):H_B>0\} \] be the open invariant cone of positive quadratic Hamiltonians. The same parameter $B$ has three readings. Its component along the compact directions determines the additive normalization of the moment map; its eigenspaces determine the polarization; and, when $B$ is real and positive, its quadratic form determines the covariance of the Gaussian ordering prior. \begin{theorem}[Three readings of the ordering parameter] \label{thm:three} Let $B\in\mathfrak{sp}(V,\omega)^{\mathbb C}$. \begin{enumerate} \item[\textnormal{(i)}] \emph{Zero-point shift.} In the ordering $\star_B$, the quadratic moment map is \begin{equation}\label{eq:muB} \langle\mu_B(x),A\rangle = H_A(x)-\frac{\lambda}{4}\tr(BA), \qquad A\in\mathfrak{sp}(V,\omega). \end{equation} On $\mathfrak k_J$, only $B_{\mathfrak k}$ contributes. If $\star_B$ is covariant under a compact group $K\subset U(V,\omega,J)$, then $B$ commutes with $K$ and the second term in \eqref{eq:muB} is a character of $\mathfrak k$, read on the compact flow as the zero-point energy. For $K=U(V,\omega,J)$ this forces \[ B=sA_0, \qquad A_0=-J, \] and gives the Cahill--Glauber character $\det^{-(1-s)/2}$. \item[\textnormal{(ii)}] \emph{Polarization.} The product $\star_B$ admits transverse right and left polarizations if and only if \begin{equation}\label{eq:B2} B^2=-1. \end{equation} Then \[ L_{\mp}=\ker(B\pm i) \] are transverse complex Lagrangians. The solutions of \eqref{eq:B2} form the complex symplectic orbit of $A_0$. Its real positive points are \[ B=-J', \qquad J'^2=-1, \qquad g_{J'}(u,v)=\omega(u,J'v)>0, \] and are precisely the covariance cells \[ Sp(V,\omega)\cdot A_0 \simeq Sp(V,\omega)/U(V,\omega,J). \] The real points $B=iR$, $R^2=1$, instead give the standard orderings associated with transverse real Lagrangians. The Moyal value $B=0$ has no polarization. \item[\textnormal{(iii)}] \emph{Prior and covariance scale.} For real $B$, the ordering function \[ D_B(u)=\exp\left[-\frac{H_B(u)}{2\lambda}\right] \] is the characteristic function of a centred Gaussian functional $\nu_B$ satisfying \begin{equation}\label{eq:varianceB} \Var_{\nu_B}(h_u)=\lambda H_B(u). \end{equation} It is a probability measure if and only if $H_B\geq0$, that is, $B\in\overline{C^+}$. If $B\in C^+$, Williamson's theorem \cite{Wil36} gives a compatible complex structure $J'$, a decomposition into $J'$-invariant symplectic planes, and numbers $c_j>0$ such that \begin{equation}\label{eq:williamson} B = \sum_{j=1}^N c_jA_0'^{(j)}. \end{equation} Equivalently, for some $S\in Sp(V,\omega)$, \begin{equation}\label{eq:covarianceB} \Sigma_B = \frac{\lambda}{2}\, S\operatorname{diag} (c_1,c_1,\ldots,c_N,c_N)S^T, \end{equation} where $\Sigma_B$ is the covariance of the phase-space prior $\nu_B$. Hence its Williamson symplectic eigenvalues are \begin{equation}\label{eq:covscaleB} \sigma_j(\Sigma_B) = \frac{\lambda}{2}c_j. \end{equation} The prior is transport-positive at central character $1/\lambda$ if and only if \begin{equation}\label{eq:transportbound} c_j\geq1 \quad\text{for all }j, \qquad\text{equivalently}\qquad \sigma_j(\Sigma_B)\geq\frac{\lambda}{2}. \end{equation} Equality in every plane gives \begin{equation}\label{eq:halfcellcov} \Sigma_B = \frac{\lambda}{2}\Sigma_{J'}. \end{equation} Thus the minimal transport-positive prior is the convolution square root of the balanced cell: \[ \Sigma_B+\Sigma_B = \lambda\Sigma_{J'}. \] Equivalently, \[ c_j=1\ \text{for all }j \quad\Longleftrightarrow\quad B^2=-1 \quad\Longleftrightarrow\quad B=-J'. \] For $c_j>1$, writing $c_j=\coth\beta_j$ identifies the excess covariance in each plane with a finite temperature. \end{enumerate} Consequently, within the Gaussian family, the orderings that admit a $\star$-polarization and whose ordering prior is a probability measure are exactly the covariance-cell orderings. \end{theorem} \begin{proof} Equation~\eqref{eq:muB} is Lemma~\ref{lem:gauss}(2). The trace orthogonality of $\mathfrak k_J$ and $\mathfrak p_J$ shows that $B_{\mathfrak p}$ does not contribute on $\mathfrak k_J$. Covariance follows from Lemma~\ref{lem:gauss}(4). The centralizer of $U(V,\omega,J)$ in $\mathfrak{sp}(V,\omega)$ is $\mathbb RA_0$, which proves~(i). By Lemma~\ref{lem:gauss}(3), the right and left polarizations are the eigenspaces of $B$ with eigenvalues $-i$ and $i$. They are transverse and span $V^{\mathbb C}$ exactly when $B^2=-1$. If $B$ is real, $J'=-B$ is a symplectic complex structure, and $H_B>0$ is precisely the compatibility condition for $J'$. This proves~(ii). For~(iii), comparison of \[ D_B(tu) = \exp\left[-\frac{t^2H_B(u)}{2\lambda}\right] \] with \[ \mathbb E_{\nu_B} e^{\,it h_u/\lambda} = \exp\left[ -\frac{t^2}{2\lambda^2} \Var_{\nu_B}(h_u) \right] \] gives \eqref{eq:varianceB}. Williamson reduction gives \eqref{eq:williamson}; in each symplectic plane, \[ H_B=\frac{c_j}{2}g_{J'}, \] so the corresponding phase-space covariance is $\frac{\lambda c_j}{2}\Sigma_{J'}$, proving \eqref{eq:covarianceB}--\eqref{eq:covscaleB}. In one plane, transport positivity is equivalent to the Gaussian covariance inequality \cite{Hol,Fol} \[ S(u,u)S(v,v) \geq \left(\frac{\lambda}{2}\right)^2 \omega(u,v)^2, \] hence to $c_j\geq1$. Williamson decomposition reduces the general case to the product of these one-plane conditions. Equality in all planes gives $c_j=1$, hence $B^2=-1$ and $\Sigma_B=\frac{\lambda}{2}\Sigma_{J'}$. Its convolution square has covariance $\lambda\Sigma_{J'}$, the balanced covariance cell of scale~$\lambda$. \end{proof}

\begin{remark}[Cell scale and prior scale] The scale $\lambda$ belongs to the star algebra and to the full balanced covariance cell \[ \Sigma_{\mathrm{cell}}=\lambda\Sigma_{J'}. \] The ordering function contains its convolution square root, whose covariance is \[ \Sigma_{\mathrm{prior}} = \frac{\lambda}{2}\Sigma_{J'}. \] For a general positive Gaussian ordering, the dimensionless Williamson coefficients of $B$ dilate this prior plane by plane: \[ \sigma_j(\Sigma_B) = c_j\,\frac{\lambda}{2}. \] Thus $B$ does not replace the scale $\lambda$: $\lambda$ fixes the absolute resolution, while the $c_j$ measure the covariance relative to the minimal cell prior. \end{remark}

\subsection{Yoshioka's formula for quadratic Hamiltonians} Fix an ordering parameter $B\in\mathfrak{sp}(V,\omega)^{\mathbb C}$ and let $A\in\mathfrak{sp}(V,\omega)^{\mathbb C}$ generate the quadratic Hamiltonian $H_A$. Yoshioka's formula separates the star exponential into a scalar amplitude and a Gaussian phase. The dependence on the ordering is carried entirely by $B$. \begin{proposition}[Yoshioka's formula] \label{prop:yoshioka} Set \begin{equation}\label{eq:MtCt} M_t = \cosh\left(\frac t2A\right) +iB\sinh\left(\frac t2A\right), \qquad C_t = 2\sinh\left(\frac t2A\right)M_t^{-1}. \end{equation} On every interval on which $\det M_t\neq0$, \begin{equation}\label{eq:yoshioka} \exp_{\star_B}\left(\frac{it}{\lambda}H_A\right) = \frac{ \exp\left[\frac{it}{4}\tr(BA)\right] }{ \sqrt{\det M_t} } \exp\left[\frac{i}{\lambda}H_{C_t}\right]. \end{equation} The branch of the square root is fixed locally by $\sqrt{\det M_0}=1$. Moreover, $C_t\in\mathfrak{sp}(V,\omega)^{\mathbb C}$. For the Moyal ordering $B=0$, \begin{equation}\label{eq:yoshiokaMoyal} \exp_{\star_M}\left(\frac{it}{\lambda}H_A\right) = \det\cosh\left(\frac t2A\right)^{-1/2} \exp\left[ \frac{i}{\lambda} H_{\,2\tanh(\frac t2A)} \right]. \end{equation} \end{proposition} \begin{proof} For $B=0$, insert the Gaussian ansatz \[ F_t=c_t\exp\left[\frac{i}{\lambda}H_{C_t}\right] \] into \[ \partial_tF_t = \frac{i}{\lambda}H_A\star_MF_t, \qquad F_0=1. \] The quadratic and scalar parts give, respectively, a matrix Riccati equation and a linear determinant equation. Their solutions are \[ C_t=2\tanh\left(\frac t2A\right), \qquad c_t=\det\cosh\left(\frac t2A\right)^{-1/2}, \] which proves \eqref{eq:yoshiokaMoyal}. For general $B$, use the intertwining relation \[ F\star_BG = T_B\bigl(T_B^{-1}F\star_MT_B^{-1}G\bigr) \] and \[ T_BH_A = H_A-\frac{\lambda}{4}\tr(BA). \] The constant shift produces the factor $\exp[\frac{it}{4}\tr(BA)]$. On a quadratic Gaussian, \[ T_B \exp\left[\frac{i}{\lambda}H_C\right] = \det\left(1+\frac i2BC\right)^{-1/2} \exp\left[ \frac{i}{\lambda} H_{\,C(1+\frac i2BC)^{-1}} \right]. \] Substituting $C=2\tanh(\frac t2A)$ and using \[ M_t = \cosh\left(\frac t2A\right) \left( 1+iB\tanh\left(\frac t2A\right) \right) \] gives \eqref{eq:yoshioka}. \end{proof} In the notation of~\cite[\S3.4]{Yos17}, the prefactor is written \[ 2^N\det\bigl( I-\kappa+e^{-2t\alpha}(I+\kappa) \bigr)^{-1/2}, \] with \[ \alpha\leftrightarrow\frac12A, \qquad \kappa\leftrightarrow-iB. \] The square root makes the formula locally two-valued, as emphasized in~\cite{OMMY05}. The hypersurface \[ \det M_t=0 \] is the caustic at which this Gaussian-symbol expression ceases to be regular; continuation across it requires a choice of metaplectic branch or a distributional realization. For the oscillator in the Moyal ordering, \[ \det\cosh\left(\frac t2A_0\right)^{-1/2} = \cos(t/2)^{-N}. \] Its poles occur at the caustics of the Moyal symbol. Analytic continuation to imaginary time gives the Mehler factor used in Theorem~\ref{thm:ncchar}.

\subsection{Ordering data as one metaplectic matrix element} \label{sec:metaplectic} The preceding results separate the ordering data into three pieces: the Gaussian ordering function on translations, the zero-point character on rotations, and the overlap amplitude on squeezes. We now show that, for the cell ordering, these are restrictions of one function on the affine metaplectic group. The star exponential $E$ of Section~\ref{sec:kahler} represents the affine unitary group $G_J$, whose quadratic part consists of the rotations preserving the cell. To include arbitrary quadratic Hamiltonians, we start from their Moyal star exponentials and transport them to the cell ordering through the Gaussian intertwiner $T$: \begin{equation}\label{eq:Etilde} \widetilde E(e^{tA}) := T\!\left( \exp_{\st_M}\left(\frac{it}{\lambda}H_A\right) \right) = \exp_\st\left(\frac{it}{\lambda}\,TH_A\right), \qquad A\in\mathfrak{sp}(V,\omega). \end{equation} The first expression defines $\widetilde E$, while the second follows from the intertwining identity \[ T(F\st_M G)=TF\st TG. \] Since \[ TH_A = H_A-\frac{\lambda}{4}\tr(A_0A), \] transport from the Moyal to the cell ordering changes only the zero-point normalization of the quadratic Hamiltonian. By Proposition~\ref{prop:yoshioka} with $B=A_0$, $\widetilde E(e^{tA})$ is a Gaussian symbol with a determinant square root. The resulting expression is single-valued on the metaplectic double cover and only locally defined, up to sign, on $Sp(V,\omega)$. Define \begin{equation}\label{eq:Psi} \Psi(S,u,t) := \tau\bigl( \rho_0\st\widetilde E(S)\st E(u,t) \bigr) = \bigl(\widetilde E(S)\st E(u,t)\bigr)(0). \end{equation}

 \begin{theorem}[Ordering, zero-point character and squeeze amplitude] \label{thm:metaplectic} The function $\Psi$ has the following restrictions. \begin{enumerate} \item \emph{Translations.} On the Heisenberg group, \begin{equation}\label{eq:PsiHeisenberg} \Psi(1,u,t) = D_J(u)e^{it/\lambda}. \end{equation} More generally, if $J'=SJS^{-1}$ and \[ \rho'_0 = \widetilde E(S)\st\rho_0\st\widetilde E(S)^{-1}, \] then $\rho'_0$ is the cell of $J'$, expressed in the ordering of $J$, and \begin{equation}\label{eq:PsiSqueezedCell} D_{J'}(u) = \tau(\rho'_0\st E(u)) = D_J(S^{-1}u). \end{equation} Thus the Gaussian ordering functions of the covariance cells are the translation matrix elements of the metaplectic orbit of the vacuum. \item \emph{Quadratic transformations.} On the symplectic group, \begin{equation}\label{eq:PsiSymplectic} \Psi(e^{tA},0,0) = \det\left( \cosh\left(\frac t2A\right) +iA_0\sinh\left(\frac t2A\right) \right)^{-1/2}. \end{equation} For a rotation $g=e^{tA}$, $A\in\kk_J$, this reduces to \begin{equation}\label{eq:PsiRotation} \Psi(g,0,0)=\det(g)^{-1/2}, \end{equation} the zero-point character of the Moyal ordering. The character of the ordering $T^{-k}$ is its $k$-th power, while the cell star exponential is normalized by \begin{equation}\label{eq:normalizedRotation} E(g) = \frac{\widetilde E(g)}{\Psi(g,0,0)}. \end{equation} For a squeeze $e^{tX}$, $X\in\pp_J$, \begin{equation}\label{eq:PsiSqueeze} \Psi(e^{tX},0,0) = \det\cosh(tX)^{-1/4}, \end{equation} the overlap amplitude of the original and squeezed cells. \end{enumerate} \end{theorem} \begin{proof} Equation~\eqref{eq:PsiHeisenberg} follows from \[ \tau(\rho_0\st F)=F(0) \] and the translation formula \eqref{eq:Etranslreal}. Conjugation by $\widetilde E(S)$ preserves the product, involution and trace, and implements $u\mapsto Su$. Hence \[ \tau(\rho'_0\st E(u)) = \tau(\rho_0\st E(S^{-1}u)) = D_J(S^{-1}u), \] which is $D_{J'}(u)$. For the quadratic restriction, evaluate Yoshioka's formula \eqref{eq:yoshioka} at the origin with $B=A_0$. The Gaussian phase then equals one and only the determinant amplitude remains, giving \eqref{eq:PsiSymplectic}. For $A\in\kk_J$, on the eigenspaces of $A_0$ in $V^{\C}$, where $A_0=\mp i$ and $A$ acts by $P_A$ and $\overline{P_A}$, one has $M_t=e^{\pm tA/2}$; hence $\det M_t=e^{\frac t2(\tr P_A-\tr\overline{P_A})}=e^{t\tr P_A}=\det(g)$, the determinant of $g$ on $V_J$, which is \eqref{eq:PsiRotation}. For $X\in\pp_J$, $A_0$ anticommutes with $\sinh(\tfrac t2X)$ and commutes with $\cosh(\tfrac t2X)$, so $M_t'=A_0M_tA_0^{-1}=\cosh(\tfrac t2X)-iA_0\sinh(\tfrac t2X)$ has the determinant of $M_t$ and $M_tM_t'=\cosh^{2}(\tfrac t2X)+\sinh^{2}(\tfrac t2X)=\cosh(tX)$, using $A_0^{2}=-1$. Thus $(\det M_t)^{2}=\det\cosh(tX)>0$, and $\det M_0=1$ fixes the sign, which gives \eqref{eq:PsiSqueeze}. Finally \eqref{eq:normalizedRotation} follows from \eqref{eq:detshift}. \end{proof} The theorem identifies the three ordering data as restrictions of one positive-type function on the affine metaplectic group: \[ \begin{array}{ccl} \HV &\longrightarrow& \text{ordering function }D_J \text{ and central character},\\[2mm] U(V,\omega,J) &\longrightarrow& \text{zero-point character},\\[2mm] \exp(\pp_J) &\longrightarrow& \text{squeezed-cell overlap}. \end{array} \] The determinant square root is the common metaplectic origin of the zero-point character and the squeeze amplitude. In operator notation, with \[ \varpi(S):=\Op(\widetilde E(S)), \] the operators $\varpi(S)$ form the metaplectic representation \cite[Ch.~4]{Fol} and \begin{equation}\label{eq:PsiOperator} \Psi(S,u,t) = \big\langle \varpi(S)\pi(u,t)e_0,e_0 \big\rangle. \end{equation} Moreover, \[ \widetilde E(S)(x) = \langle\varpi(S)e_x,e_x\rangle, \qquad D_{J'}(u) = \langle W(u)\varpi(S)e_0,\varpi(S)e_0 \rangle. \] Thus the ordering functions of the cells are the diagonal Heisenberg matrix elements on the metaplectic orbit of the vacuum, as proposed in~\cite[\S5.3]{AT2}.

\section{Summary}\label{sec:summary}

\begin{table}[h]
\centering
\renewcommand{\arraystretch}{1.25}
\small
\begin{tabular}{@{}lll@{}}
\toprule
\textbf{Statistics} & \textbf{Group side} & \textbf{Cell side}\\
\midrule
spectral alternatives & $\varphi_m$; character $\chi_\lambda$ & level $m$; sphere $H_0=r$\\
spectral mixture & p.d.\ class function $\psi_p$ & rotation-invariant law $p$ on $V$\\
law of the atom & Bochner--Godement $\nu_p$ & mixed Poisson law of the level\\
amplitude (Accardi) & $f\in\Fock$ & $a\sqrt{\rho_{J,\lambda}}$\\
level law & $\nu(m)=\|P_mf\|^{2}$ & $\Pi_m(|z|^{2}/\lambda)$ for $f=e_z$\\
characteristic function & $\PP_p[E(g)]$ & Gaussian (translations), Poisson (rotations)\\
independence & convolution $\ast$ & star product $\st$\\
Gibbs ensemble & heat kernel of $\HV$ & negative binomial; cell $\times\coth\beta$\\
\midrule
ordering = prior & Haar on $S_n$ (Moyal, $D=1$) & noise $\delta_0$; weights $m+\frac N2$\\
cell & Gaussian $D_J$ & $\rho_{J,\lambda/2}$; highest weights $m$\\
Gaussian orderings & parameter $B$ (Yoshioka) & zero-point $B_{\kk}$; polar.\ $B^{2}=-1$; prior $H_B\ge0$\\
MaxEnt prior & Gibbs law on the levels & Planck; $D_J^{\coth\beta}$, Williamson spectrum\\
ignorance of the level & character $\chi_\lambda$ & limit $\beta\to0$\\
signed prior & $D_J^{-1}$; the cone $-C^{+}$ & deconvolution\\
\bottomrule
\end{tabular}
\caption{Statistical dictionary.}
\label{tab:stat}
\end{table}

\noindent The three features of quantum theory named in the Introduction
have been identified on the flat K\"ahler cell. \emph{Ordering:} Fronsdal's
equations, whose weight is the moment map, leave an ordering function on the
translations and a character on the rotations (\S\ref{sec:fronsdal}), and
these are priors (\S\ref{sec:prior}). \emph{Irreducibility:} the
$\st$-polarization selects the cell, and under Fronsdal's transform the
irreducible sector is the ideal of one idempotent, which is at the same time
the reproducing kernel space of the lowest band, the induced representation
and the GNS space of the cell (\S\ref{sec:plancherel}, Appendix~\ref{sec:rkhs}); the higher bands are vector
coherent states. \emph{Statistics:} the ordering function is the characteristic
function of a law, of positive type for one of two group structures
(Remark~\ref{rem:twopos}). For the Gaussian orderings the three are conditions on
one element of $\mathfrak{sp}(V,\omega)^{\C}$, and what they leave free is one
vacuum matrix element of the metaplectic representation
(\S\ref{sec:yoshioka}). Table~\ref{tab:stat} collects the statistical
dictionary.

\smallskip
\noindent\emph{A direction for future research: transport beyond the
polarized sector.} Hamiltonian star exponentials transport covariance cells
and their polarizations along the classical action
(Proposition~\ref{prop:celltransport}), while squeezes transport one cell
algebra to another~\cite{CC}. A natural next question is to classify the
positive maps of the transport algebra that do not preserve the polarized
ideal. This lies outside the present paper, which concerns the construction
and statistical interpretation of the star exponential and introduces no
measurement or state-update rule.

\smallskip
\noindent\emph{A second direction: connections and fields of cells.} On a flat
cell all the orderings $\st_B$ have constant coefficients and share one flat
symplectic connection; the ordering is a tensor, not a connection. A
connection enters when the cell varies from point to point: in Fedosov's
construction \cite{Fed94} a symplectic connection $\nabla$ produces a star
product, the ordering $\st_B$ can be used on each tangent space provided
$\nabla B=0$, and for $B=-J$ on a K\"ahler manifold this is the star product of
Wick type \cite{BW97}. Perrone \cite{Per15} has described the dual connections
of information geometry through the Cartan decomposition of
$\mathfrak{gl}(n,\R)$: the part of the connection form in $\pp$ is the Amari
tensor, and duality reverses it. For a symplectic connection and the
decomposition $\kk_J\oplus\pp_J$ used here, the Cartan involution is conjugation
by $J$, so that
\[
\nabla^{*}=J\,\nabla\,J^{-1},\qquad \tfrac12(\nabla-\nabla^{*})=\tfrac12\,J\,(\nabla J)\ \in\ \pp_J ,
\]
and $\nabla$ is self-dual if and only if $\nabla J=0$, i.e.\ if it preserves the
polarization. In the terms of Theorem~\ref{thm:metaplectic}, the part of the
holonomy in $\kk_J$ contributes zero-point phases, the part in $\pp_J$ moves the
cell, and duality reverses the squeeze. Since two symplectic connections
differ by a symmetric tensor of rank three, i.e.\ by a cubic Hamiltonian, as
the Amari tensor is, this suggests that the triad of this paper has a
counterpart one degree higher, with quadratic Hamiltonians for the ordering
and cubic ones for the connection. We have not pursued this.

\smallskip
\noindent\emph{Open points.} (1) For a general compact $K\subset U(N)$ the
level-$m$ kernel is a highest-weight kernel only where $\zeta^{\otimes m}$ is a
highest-weight vector of $K$; for $K=O(N)$ this is the cone $z^{\T}z=0$, and
the decomposition should be organized by the irreducible components of
the polynomials under $K$ (multiplicity-free actions) and the dual
pair~\cite{Howe}, with multiplicities given by reduced
spaces~\cite{GS82}. (2) For the squeezes
$\pp_J$ star multiplication is of second order and the potential formula
fails; Proposition~\ref{prop:yoshioka} gives their star exponential, but the
analogue of the Poisson decomposition for the noncompact group ($SU(1,1)$,
the disc, as in~\cite{DSV}) and the level laws of squeezed cells are not
treated here. (3) The extension to curved K\"ahler orbits, in particular the
compact coadjoint orbits of semisimple groups, where the prior is carried
by the stabilizer fibre and the vector coherent states of Appendix~\ref{sec:vcs} are
the rule (for $SU(2)$ it yields Fronsdal's one-parameter
family), and the noncompact Hermitian symmetric
spaces, and (4) the non-K\"ahler example $E(2)$ (the cylinder), where the
prior lives on the sheets of the exponential map, lie outside the flat
K\"ahler setting and are treated separately.

\section*{AI Collaboration Statement} Generative AI tools were used during the preparation of this manuscript as editorial and expository aids. Their assistance included rewriting and reorganizing passages, improving the clarity of mathematical arguments, reformulating or expanding proofs and explanatory passages from material and directions supplied by the author, suggesting terminology, and checking notational and presentational consistency. The research program, mathematical constructions, results, interpretations, historical claims, and conclusions are those of the author. AI-generated suggestions were treated as provisional text and were critically reviewed, revised, and, where necessary, corrected by the author. The author takes full responsibility for the accuracy, originality, citations, and scientific content of the manuscript.

\appendix
\part*{Appendix}
\addcontentsline{toc}{part}{Appendix}
\section{Harmonic analysis: reproducing kernels, bands and sampling}\label{sec:rkhs}

This appendix develops the harmonic analysis behind
\S\ref{sec:plancherel}. It is not needed for the main result.

Sampling theory works with closed translation-invariant subspaces of
$L^{2}(G)$ on which point evaluation is continuous: reproducing kernel
Hilbert spaces. Christensen and \'Olafsson \cite[Proposition~2.2]{CO} show
that such a space $\mathcal H$ has a kernel $\phi\in\mathcal H$ with $f=f\ast\phi$ for all
$f\in\mathcal H$, $\phi(x^{-1})=\overline{\phi(x)}$, and that $f\mapsto f\ast\phi$ is the
orthogonal projection onto $\mathcal H$; their spaces of bandlimited functions are
of this kind \cite[Theorem~6.3]{CO}. That functions of positive type are
the kernels of such spaces, and that they are the group-side counterpart of
the star exponential, was the starting point of \cite[\S5.2]{AT2}. In this
appendix we show that Fronsdal's adapted Fourier transform turns this
structure into a one-sided ideal of the star algebra generated by an
idempotent; that for an idempotent of rank one the ideal is Fronsdal's
$\st$-polarization and the space is his induced representation; and that
the bandlimited spaces of \cite{CO} are the ideals of the Poisson
projectors.

\emph{Dictionary with sampling theory.} The setting of this paper is close to that of sampling
theory on commutative spaces \cite{CO}. There, $(U(n)\ltimes H_n,U(n))$ is a
Gelfand pair, its bounded spherical functions are the Laguerre functions
$\varphi_{\lambda',m}(z,t)=e^{i\lambda't}L^{(n-1)}_m(|\lambda'||z|^{2}/2)e^{-|\lambda'||z|^{2}/4}$ (with
$L^{(n-1)}_m(0)=1$), the spectrum is the Heisenberg fan, indexed by the
central character $\lambda'$ and the level $m$, and a function is
\emph{bandlimited} when its spherical transform is supported in a bounded
part of the fan. In this paper the central character is fixed,
$\lambda'=1/\lambda$, and the level $m$ is the eigenvalue of the central
Hamiltonian $H_0$; the functions $\varphi_{1/\lambda,m}$ are, after the normalization
$|z|^{2}=g_J(u,u)$, the functions $D^{(m)}(u)\,e^{it/\lambda}$ of \eqref{eq:invariantD}. What a sampling theorist calls the spectral
measure of a positive-definite function is what a statistician calls its
law, and Sections~\ref{sec:primer}--\ref{sec:prior} exploit this coincidence. This appendix makes the link with sampling theory itself: Fronsdal's transform maps the
bandlimited spaces of \cite{CO} to the ideals of the Poisson projectors, and
the lowest band to the $\st$-polarization, which is Fronsdal's induced
representation (Corollaries~\ref{cor:rank1} and~\ref{cor:band}).

\subsection{Reproducing kernel spaces are ideals of idempotents}
\begin{theorem}\label{thm:rkhs}
Let $p$ be a self-adjoint idempotent of the cell algebra, $p^{*}=p=p\st p$, with
$\tau(p)<\infty$, and $\phi_p(g)=\tau(p\st E(g))$.
\begin{enumerate}
\item $\phi_p$ is of positive type, $\phi_p\ast\phi_p=\phi_p$ and
$\phi_p(g^{-1})=\overline{\phi_p(g)}$. The space
\[
\mathcal H_p=\{\Phi\in L^{2}_\lambda(\HV):\ \phi_p\ast\Phi=\Phi\}
\]
is closed, invariant under right translations, and $\Phi\mapsto\phi_p\ast\Phi$ is the
orthogonal projection onto it. It is a reproducing kernel Hilbert space:
$\Phi(g)=\langle\Phi,\mathcal K_g\rangle$ with $\mathcal K_g(h)=\phi_p(hg^{-1})=\tau\big(p\st E(hg^{-1})\big)$. Every closed
right-invariant reproducing kernel subspace of $L^{2}_\lambda(\HV)$ is of this
form.
\item $\EE\phi_p=p$, and $\EE$ maps $\mathcal H_p$ isometrically onto the left ideal
\[
\{F\in\mathcal A^{2}_J:\ F\st p=F\},\qquad \|\Phi\|^{2}=\tau\big((\EE\Phi)^{*}\st\EE\Phi\big),
\]
intertwining the right translations with left star
multiplication by $E(g)$.
\end{enumerate}
\end{theorem}
\begin{proof}
(1) For $A=\sum_ic_iE(g_i)$,
$\sum_{i,j}c_i\bar c_j\,\phi_p(g_j^{-1}g_i)=\tau\big((A\st p)^{*}\st(A\st p)\big)\ge0$ by
\eqref{eq:positivity}. The other properties of $\phi_p$ are Lemma~\ref{lem:phiA}
with $p^{*}=p=p\st p$, and $\|\phi_p\|^{2}=\tau(p)$. Since
$(\phi_p\ast\Phi)(g)=\int\phi_p(gh^{-1})\Phi(h)\,dv(h)$, the value at $g$ is the inner
product with $\mathcal K_g=\overline{\phi_p(g\,\cdot^{-1})}=\phi_p(\cdot\,g^{-1})$. Conversely, by the
argument of \cite[Proposition~2.2]{CO} a closed right-invariant reproducing
kernel subspace has a kernel $\phi\in L^{2}_\lambda(\HV)$ with $\phi\ast\phi=\phi$ and
$\phi(g^{-1})=\overline{\phi(g)}$; then $p=\EE\phi$ is a self-adjoint idempotent with
$\tau(p)=\tau(p^{*}\st p)=\|\phi\|^{2}<\infty$.
(2) Lemma~\ref{lem:phiA} and $\EE(\phi_p\ast\Phi)=\EE\Phi\st p$; right star multiplication
by $p$ is an orthogonal projection of $\mathcal A^{2}_J$ for the inner product
$\tau(G^{*}\st F)$.
\end{proof}
In operator terms $p$ is the symbol of an orthogonal projector $P$ of rank
$\tau(p)$, and $\phi_p(g)=\Tr(P\pi(g))$. The theorem is the mirror image, under $g\mapsto g^{-1}$, of the convention of \cite{CO},
where the spaces are left invariant and $f=f\ast\phi$; the transform $\EE$ then
maps them to the right ideals $\{F:p\st F=F\}$. We use the right-invariant
form because it is the one in which Fronsdal states his induced
representations (\S\ref{tour:polar}).

\begin{corollary}[Rank one: $\st$-polarization and induced representation]\label{cor:rank1}
Let $p=\rho_0=\Omega_{J,\lambda}$, the cell at the origin, for which $\tau(p)=1$. Then
$\phi_p=\phi_J$ with $\phi_J(g)=E(g)(0)=D_J(u)e^{it/\lambda}$.
\begin{enumerate}
\item \emph{Induced representation.} $\mathcal H_J:=\mathcal H_{\rho_0}$ is the space of
$\Phi\in L^{2}_\lambda(\HV)$ with
\[
\big(l(w)+i\,l(Jw)\big)\Phi=0\qquad(w\in V),
\]
i.e.\ the functions covariant on the left under the complex polarization
spanned by the $w+iJw$ and $\cen$, with the right regular action: the
representation of $\HV$ induced from a character of a complex subalgebra, in
Fronsdal's sense. Explicitly $\Phi(u,0)=D_J(u)\,b(u)$ with $b$ holomorphic on
$V_J$.
\item \emph{$\st$-polarization.} $\EE$ maps $\mathcal H_J$ onto the left ideal
$\{F:F\st\rho_0=F\}$, which is the Fock module $\mathcal O_J\,\Omega_{J,\lambda}$ and
is Fronsdal's $\st$-polarization for the same subalgebra:
$F\st\bar\lambda_w=0$ for all $w$, where $\bar\lambda_w=h_{w+iJw}$.
\item \emph{Kernel.} The reproducing kernel is the star exponential at the
base point, $\mathcal K_g(h)=E(hg^{-1})(0)$, and
$|\mathcal K_{(u,t)}(v,s)|^{2}=e^{-\mathcal D_J(u,v)/\lambda}$.
\end{enumerate}
\end{corollary}
\begin{proof}
$\phi_J(g)=\tau(\rho_0\st E(g))=E(g)(0)$ by \eqref{eq:rhoidempotent}.
(1) By Corollary~\ref{cor:polar} at $x=0$, $(l(w)+il(Jw))\phi_J=0$, and
$l(X)(\phi_J\ast\Phi)=(l(X)\phi_J)\ast\Phi$. Conversely, by \eqref{eq:rl} the equations
say that $b=\Phi(\cdot,0)/D_J$ satisfies $(\partial_w+i\,\partial_{Jw})b=0$, so $b$ is
holomorphic. Moreover $\EE(l(X)\Phi)=-\EE\Phi\st\tfrac i\lambda h_X$, so the equations give
$\EE\Phi\st z^{b}=(z^{b}+\lambda\partial_{\bar b})\EE\Phi=0$, i.e.\ $\EE\Phi$ is $\Omega_{J,\lambda}$ times a
holomorphic function, hence in the ideal. (2) Theorem~\ref{thm:rkhs}(2) and \S\ref{sec:fockmod}; moreover
$(a\,\Omega_{J,\lambda})\st z^{b}=a\,(z^{b}+\lambda\partial_{\bar b})\Omega_{J,\lambda}=0$. (3) Theorem~\ref{thm:rkhs}(1) and
\eqref{eq:modulus}.
\end{proof}
In operator terms $\mathcal H_J=\{g\mapsto\langle\pi(g)f,e_0\rangle:\ f\in\Fock\}$, the space of
coherent state (wavelet) transforms, and the right regular representation
on it is $\pi$. The four descriptions of this space are displayed in
\S\ref{sec:plancherel}.
The projection $\Phi\mapsto\phi_J\ast\Phi$ of sampling theory is right star multiplication
by the cell, and the kernel that reproduces is the star exponential. At
another base point $x$ the kernel is $g\mapsto E(g)(x)$ and the idempotent is
$\rho_x$.

\begin{corollary}[Bandlimited functions]\label{cor:band}
Let $K=U(N)$ and $p=\Pi_{\le M}=\sum_{m\le M}\Pi_m$, the sum of the Poisson
idempotents of Proposition~\ref{prop:proj}. Then
\[
\phi_{\le M}(g)=\sum_{m\le M}d_m\,\varphi_{1/\lambda,m}(g),\qquad
\varphi_{1/\lambda,m}(g)=\frac{\tau\big(\Pi_m\st E(g)\big)}{d_m},
\]
where the $\varphi_{1/\lambda,m}$ are the bounded spherical functions of the Gelfand pair
$(U(N)\ltimes\HV,U(N))$ at central character $1/\lambda$. Thus $\phi_{\le M}$ is, at fixed
central character, the kernel $\phi_{I}=\int_{I}\varphi\,d\widehat\mu$ of
\cite[Lemma~6.2]{CO} for the band $I=\{m\le M\}$ of the Heisenberg fan, with
Plancherel weights $d_m$, and $\mathcal H_{\Pi_{\le M}}$ is the corresponding space of
$I$-bandlimited functions (in \cite{CO} the band also contains a compact
set of central characters, integrated with the Plancherel density; here the
central character is fixed and $L^{2}$ is taken modulo the centre). Its image under $\EE$ is the left ideal of the
Poisson idempotent
$\Pi_{\le M}=\sum_{m\le M}e^{-H_0/\lambda}(H_0/\lambda)^{m}/m!$,
which is $U(N)$-invariant, and $\tau(\Pi_{\le M})=\sum_{m\le M}d_m$.
\end{corollary}
\begin{proof}
Theorem~\ref{thm:rkhs} with Proposition~\ref{prop:proj}; the spherical
functions are identified in \eqref{eq:invariantD}.
\end{proof}
The two corollaries are the two ends of one family. Since $\Pi_0=\rho_0$,
the first is the case $M=0$ of the second: \emph{the $\st$-polarization is the
space of bandlimited functions of the lowest band}, and the Fock space of
holomorphic functions is the Paley--Wiener space of the level $m=0$. The
higher bands add the ideals of the Poisson projectors $\Pi_m$ (in physical
terms, the higher Landau levels). For the Heisenberg group alone,
bandlimiting is not a polarization when $M\ge1$: the ideal of $\Pi_{\le M}$ is the
sum of $\tau(\Pi_{\le M})=\sum_{m\le M}d_m$ copies of the Fock module, and it is
irreducible only for $M=0$. The polarization is the smallest band. For the
larger group $G_J$ each single band is again irreducible, in the vector-valued
sense which we now describe.

\subsection{Internal states: higher bands as vector coherent states}\label{sec:vcs}
What does a function of a higher band describe? The answer is the one Wigner
gave for spin \cite{Wig39}: a system which, besides its position in phase
space, carries an \emph{internal state}, and the internal states form a
representation of the stabilizer of a point. A translation moves the system
and leaves the internal state alone; a rotation about the point moves the
system and also rotates the internal state. So far the internal state was
trivial: the stabilizer $K\times Z$ of the origin acts on the vacuum by a
character, the zero-point energy. The simplest physical example of a
nontrivial one is a charged particle in a magnetic field: the points of the
cell are the positions of the guiding centre, the internal state is the
cyclotron motion, and the bands are the Landau levels.

The same structure is familiar in time--frequency analysis and radar, where
$\HV$ is the group of time and frequency shifts. For a pure state $\varrho$ the
characteristic function $\chi_\varrho(u)=\tau(\varrho\st E(u))$ is Woodward's ambiguity
function of the pulse \cite{Woo53}, and $D_J$ is that of the Gaussian pulse.
In operator terms the functions of the band $m$ are the short-time Fourier
transforms $g\mapsto\langle\pi(g)f,h\rangle$ whose window $h$ lies in the level $m$: for
$N=1$ the $m$-th Hermite function. The lowest band is the Gabor transform
with Gaussian window, and the higher bands are the spaces of Gabor
transforms with Hermite windows, which are spaces of polyanalytic functions
\cite{Abr10}; sampling with several windows at once is the theory of Gabor
superframes \cite{GL09}. The window is the internal state.

Vector coherent state theory \cite{RR91} is the general form of this idea: it
replaces the character by an irreducible representation $\sigma$ of the
stabilizer on a finite-dimensional space $W$: the coherent states, the
symbols and the reproducing kernel then take values in $W$ and $\End W$, and
the representation is realized on holomorphic sections of a homogeneous
vector bundle, as in the geometric realizations of the discrete series
\cite{Wol01}. The reproducing kernels of such spaces of sections are
treated by Bertram and Hilgert \cite{BH98}. On a flat cell the whole theory
is explicit.

\begin{proposition}[Vector coherent states on a cell]\label{prop:vcs}
Let $\sigma$ be an irreducible unitary representation of $K$ on $W$, and let
$U(k)=\Op(E(k))$, i.e.\ $U(k)a=a\circ k^{-1}$ on $\Fock$. The first two
statements are in operator terms; the last two are in the cell algebra.
\begin{enumerate}
\item $\pi_\sigma(k,u,t)=\pi(u,t)\,U(k)\otimes\sigma(k)$ is an irreducible unitary
representation of $G_J$ on $\Fock\otimes W$, and every irreducible unitary
representation of $G_J$ with central character $e^{it/\lambda}$ is of this form.
\item $\Fock\otimes W$ is the space of square-integrable holomorphic sections of the
homogeneous bundle $G_J\times_{K\times Z}W\to V$. Its reproducing kernel is $\mathcal K(x,y)=e^{\Phi_J(\bar y,x)/\lambda}\,\mathrm{Id}_W$, an invariant kernel in the sense
of \cite[Theorem~2.1]{BH98}, and it is the only one up to a factor.
\item The star exponential is $E_\sigma(g)=E(g)\otimes\sigma(k)$, with values in
$\mathcal A_J\otimes\End W$. It satisfies Fronsdal's equations
\eqref{eq:fronsdal} with the matrix-valued moment map
\[
\mu_\sigma(X)=h_X-i\lambda\,d\sigma(A),\qquad X=(A,u,s),
\]
and $(\tau\otimes\tr)\,E_\sigma(k)=\chi_\sigma(k)/\det(1-k^{-1})$ for $k\in K$. The weights
$\mu+\lambda c$ of Theorem~\ref{thm:fronsdal}(2) are the case $\dim W=1$.
\item For $K=U(N)$, the band $m$ of Corollary~\ref{cor:band}, i.e.\ the left
ideal $\{F:F\st\Pi_m=F\}$ with $G_J$ acting by $F\mapsto E(g)\st F\st E(k)^{-1}$, is the
representation $\pi_\sigma$ with $\sigma$ the dual of $\Sym^{m}\C^{N}$. Its vector of
$K$-invariants is $\Pi_m$, and the spherical function $\varphi_{1/\lambda,m}$ is the
corresponding matrix coefficient.
\end{enumerate}
\end{proposition}
\begin{proof}
(1) The restriction to $\HV$ of a representation with this central character
is a multiple of $\pi$ (Stone--von Neumann), $\pi$ extends to $K$ by $U$, and the
multiplicity space carries a representation of $K$; irreducibility of the
whole is that of $\sigma$ (Mackey). (2) The stabilizer $K\times Z$ of the origin acts on
the fibre by $\sigma$ and the central character, irreducibly, and $G_J$ is
transitive on $V$: this is the situation of Kobayashi's theorem
\cite[Theorem~2.5]{BH98}, which gives the uniqueness of the invariant kernel
and, again, irreducibility. (3) $E_\sigma$ is the symbol of $\pi_\sigma$; differentiate
$E(ge^{\varepsilon X})\otimes\sigma(ke^{\varepsilon A})$ and use Theorem~\ref{thm:fronsdal}; the trace is
Theorem~\ref{thm:char}. (4) By \eqref{eq:rho0} and Proposition~\ref{prop:proj}, the ideal consists of
the functions $\sum_\alpha a_\alpha(z)\,\overline{f_\alpha(z)}\,\Omega_{J,\lambda}$ with $(f_\alpha)$ a basis of the
homogeneous polynomials of degree $m$ and $a_\alpha$ holomorphic; since $\Pi_m$ commutes with
$E(k)$ the action is well defined, and it is $\pi(g)a_\alpha\otimes\overline{U(k)f_\alpha}$.
\end{proof}
Thus the scalar coherent states are the lowest band, and the higher bands
of sampling theory are the vector coherent state representations whose
fibre is the level: a function of band $m$ is a holomorphic function with
values in $\Sym^{m}\C^{N}$, times the Gaussian of the cell. In the triad of the
Introduction the change is the following. The zero-point energy is no longer a character but a representation of the stabilizer; the irreducible sector
is the ideal of an idempotent of rank $\dim W$ on which the stabilizer acts
irreducibly; and the state is no longer pure for the Heisenberg group, but
it is the unique $K$-invariant state of its band. We do not develop this
further. On curved orbits the vector-valued case is the general one: the
realizations are those on homogeneous holomorphic vector bundles over flag
domains, whose fibre is an irreducible representation of the stabilizer
\cite{Wol01}.

\begin{remark}[Sampling as a family of cells]\label{rem:sampling}
For $\Phi\in\mathcal H_J$ with $F=\EE\Phi=a\,\Omega_{J,\lambda}$ the sample $\Phi(g)$ at $g=(u,t)$ is,
up to a phase, $a(x)e^{-|x|^{2}/2\lambda}$ at the point $x=-u$, and
$|\Phi(g)|^{2}=\tau(F^{*}\st\rho_x\st F)$: sampling a function of the reproducing
kernel space is measuring its element of the Fock module in a family of
cells. A set of points $\{x_i\}$ is a sampling set, i.e.\ the translated
kernels form a frame \cite[\S2]{CO}, if and only if
\[
A\,\tau(F^{*}\st F)\ \le\ \sum_i\tau\big(F^{*}\st\rho_{x_i}\st F\big)\ \le\ B\,\tau(F^{*}\st F)\qquad(F\st\rho_0=F)
\]
for some $0<A\le B$; in operator terms $A\le\sum_i\Op(\rho_{x_i})\le B$ on $\Fock$, so
that the cells $\rho_{x_i}$ form, up to normalization, a
discrete positive operator-valued measure. The oscillation estimates of
\cite{CO} give this for sufficiently dense points and for every band. For
$N=1$ and the lowest band the sharp statement is the theorem of Lyubarskii
and Seip \cite{Lyu92,Sei92}: a lattice is a sampling set if and only if its
fundamental domain has area less than $2\pi\lambda$, i.e.\ there is more than
one sample per cell.
\end{remark}

\begin{remark}[Rawnsley's $\epsilon$-function]\label{rem:epsilon}
In the coherent-state quantization of K\"ahler manifolds of Rawnsley and of
Cahen, Gutt and Rawnsley \cite{Raw77,CGR1,CGR2}, a Hilbert space of
holomorphic sections has a function $\epsilon$, the norm of the coherent
vector at $x$ measured in the fibre metric; it is the density for which the
coherent projectors resolve the identity, and the Berezin symbols form a
star product when $\epsilon$ is constant (the \emph{regular} case). Both
objects of \cite[\S1]{CGR2} are defined in the cell algebra, without the
representation. Let $p$ be a self-adjoint idempotent and consider the
subspace $p\st\mathcal O_J\Omega_{J,\lambda}$ of the Fock module. Its coherent
vector at $x$ is $p\st e_x$, and
\[
\epsilon_p(x)=\tau(\rho_x\st p)=p(\bar x,x),\qquad
\int_V p\st\rho_x\st p\;dv(x)=p,\qquad \int_V\epsilon_p\,dv=\tau(p):
\]
\emph{the $\epsilon$-function of $p$ is its cell symbol}, by
\eqref{eq:rhoidempotent}. The two-point function of \cite{CGR2} is
$\psi(x,y)=\tau(\rho_x\st\rho_y)=e^{-\mathcal D_J(x,y)/\lambda}$, the cell itself,
which is the relation of $\psi$ to Calabi's diastasis proved there. For
$p=1$, the $\st$-polarization, $\epsilon\equiv1$: this is the resolution of the
unit in \eqref{eq:rhoidempotent}, and the cell is regular. It is the only
regular case, since a constant idempotent is $0$ or $1$. For the band
$p=\Pi_{\le M}$ of Corollary~\ref{cor:band},
$\epsilon_p(x)=\sum_{m\le M}e^{-|x|^{2}/\lambda}(|x|^{2}/\lambda)^{m}/m!$, the
probability that the level is at most $M$ in the coherent state at $x$
(\S\ref{sec:poisson}); it is $U(N)$-invariant but not translation invariant.
So in the statistical reading $\epsilon$ is a probability, and regularity
singles out the $\st$-polarization once more.
\end{remark}

\begin{remark}[Bandlimited states]
The bandlimited \emph{functions} are described in Corollary~\ref{cor:band};
here we ask which \emph{states} are bandlimited.
In the terminology of sampling theory \cite{CO}, a function on $\HV$ at
central character $1/\lambda$ is bandlimited when only finitely many levels occur
in its spherical transform. The finite sums $\Pi_{\le M}=\sum_{m\le M}\Pi_m$ are
then the idempotents of the bandlimited ideals, of finite trace
$\sum_{m\le M}d_m$. A bandlimited state, in the sense of the Bochner--Godement theorem on the cell (Theorem~\ref{thm:BG}), is
one whose Bochner--Godement law $\nu_p$ is supported in $\{m\le M\}$. Since
$\Pi_m(z)>0$ for $z\neq0$ and every $m$, the only ensemble on $V$ that produces
one is the point mass at the origin, whose law is concentrated at $m=0$:
every other classical ensemble spreads over all levels. Bandlimitation is
thus a property of states of the cell algebra, not of classical ensembles. Averaging translated cells maps laws on $V$ to mixtures of cells, and a cell $\rho_z$, $z\neq0$, has every level with
positive probability $\tau(\rho_z\st\Pi_m)=\Pi_m(z)$.
\end{remark}

\end{document}